\documentclass[acmsmall,nonacm]{acmart}

\setcopyright{none}
\usepackage{amsmath}
\usepackage{amsthm}
\usepackage{braket}
\usepackage{algorithm}
\usepackage{algpseudocode}
\usepackage{tikz}
\usepackage{xspace}
\usepackage{xcolor}

\usetikzlibrary{shapes.geometric}

\newcommand{\mypara}[1]{\medskip \noindent {\textbf{\textrm{#1}}}}

\renewcommand{\omega}{w}

\theoremstyle{acmdefinition}
\newtheorem{definition}{Definition}

\theoremstyle{acmplain}
\newtheorem{theorem}{Theorem}
\newtheorem{Corollary}{Corollary}
\newtheorem{example}{Example}
\newtheorem{observation}{Observation}
\newtheorem*{repeatedobs}{Observation~\ref{\originalobslabel}}

\newenvironment{restatedobservation}[1]
  {\def\originalobslabel{#1}\begin{repeatedobs}}
  {\end{repeatedobs}}

\newtheorem{lemma}{Lemma}

\begin{document}

\title[Instance-Weighted Fractional Hypertree Width]{%
  Instance-Weighted Fractional Hypertree Width:
  Choices, Separations, Hardness, and Approximation}

\author{Weiheng Su}
\affiliation{%
  \department{Department of Computer Science}
  \institution{Stony Brook University}
  \city{Stony Brook}
  \state{NY}
  \country{USA}
}

\author{C. R. Ramakrishnan}
\affiliation{%
  \department{Department of Computer Science}
  \institution{Stony Brook University}
  \city{Stony Brook}
  \state{NY}
  \country{USA}
}

\renewcommand{\shortauthors}{W. Su and C. R. Ramakrishnan}
\authorsaddresses{}

\begin{abstract}
Tree decompositions play a central role in conjunctive query evaluation.
Ordinary fractional hypertree width (FHTW) evaluates tree decompositions
based only on the query structure, whereas bounds on intermediate result
sizes also depend on relation cardinalities. We study instance-weighted
fractional hypertree width (IFHTW), which incorporates these cardinalities
into the fractional edge-cover objective for selecting a single fixed
tree decomposition, and investigate how weighting changes decomposition
selection, bounded-width classes, and approximation complexity.

First, we show that FHTW-optimal and IFHTW-optimal decompositions can
incur unbounded multiplicative gaps under the other objective.
Second, we establish separations between the bounded-width classes
defined by FHTW, IFHTW, submodular width, and instance-weighted
submodular width, exhibiting families in which one measure remains
bounded by a constant while another grows arbitrarily large.
Third, assuming the Small Set Expansion Hypothesis and $P\neq NP$,
we prove that no algorithm can approximate IFHTW within a factor of
$f(w')$ in time $n^{g(w')}$, for any computable functions $f$ and $g$
depending only on the optimal IFHTW $\omega'$, where $n$ is the number
of vertices.
Fourth, we give a polynomial-time $\mathcal{O}(\log^2 n)$-approximation
algorithm whose guarantee is independent of the ratio between the
logarithms of the largest and smallest relation cardinalities.
Given a threshold $\omega'$, the algorithm either constructs a tree
decomposition of weighted width $\mathcal{O}(\omega'\log^2 n)$ or
correctly concludes that the optimum exceeds $\omega'$.

Together, these results demonstrate that relation cardinalities affect
both decomposition selection and bounded-width classification.
These results identify limitations on extending approximation guarantees
for ordinary FHTW to IFHTW, while providing an efficient algorithm for
selecting a tree decomposition with a provable bound on its IFHTW.
This provides a foundation for query planning that accounts for
differences in relation sizes, with explicit guarantees on both planning
time and decomposition quality.
\end{abstract}


\maketitle

\section{Introduction}
\mypara{Fractional Hypertree Width and Conjunctive Query Evaluation:} Tree decompositions provide a general framework for evaluating
conjunctive queries and solving constraint satisfaction problems.
Their usefulness depends on the cost of the intermediate relations
associated with their bags. Grohe and Marx~\cite{GroheMarx2014}
introduced fractional hypertree width (FHTW), which measures each
bag by its fractional edge-cover number, and established
polynomial-time algorithms for CSP decision and Boolean
conjunctive-query evaluation when a decomposition of fixed
bounded FHTW is supplied. 

A standard FHTW-based evaluation strategy computes a fractional
hypertree decomposition, evaluates the projected join associated
with each bag using a worst-case-optimal join algorithm such as
Leapfrog Triejoin~\cite{Veldhuizen2014LeapfrogTriejoin}, and
combines the resulting bag relations using Yannakakis's
algorithm~\cite{Yannakakis1981Acyclic}.
The standard FHTW evaluation bound uses a common upper bound
$N$ for all relation cardinalities, while the fractional
edge-cover objective assigns every relation the same unit cost.
However, the AGM bound~\cite{AGM13} for each bag depends on the individual
relation cardinalities. Consequently, minimizing ordinary
FHTW need not minimize the cardinality-sensitive bounds
governing the bagwise computations.

\emph{In this paper, we study the selection of a single fixed tree decomposition that takes into account the query structure as well as relation cardinalities.}
Given a conjunctive query with hypergraph $H=(V,E)$ and
relation cardinalities $\{N_e\}_{e\in E}$, we seek a
decomposition that minimizes the largest cardinality-sensitive
AGM bound among its bags.
Equivalently, assigning each hyperedge the cost
$c_e=\log N_e$, we minimize the maximum weighted fractional
edge-cover cost of a bag.
We normalize each cost to $\bar c_e:=c_e/c_{\max}$, where
$c_{\max}:=\max_{e\in E}c_e>0$.
We study the normalized version of this objective through
\emph{\textbf{instance-weighted} fractional hypertree width (\textbf{I}FHTW).}

\subsection{Related Work}

An important subsequent development was the efficient construction
of such decompositions. Marx~\cite{Marx2010}
gave an algorithm that, for a given hypergraph $H$ and width bound $\omega$, constructs a
decomposition of width $O(w^3)$ in
$\lVert H\rVert^{O(w^3)}$ time, or correctly concludes that
$\operatorname{fhtw}(H)>w$. Thus, for fixed $w$, both decomposition
construction and evaluation for these decision problems take
polynomial time. Let $n:=|V(H)|$.
Korchemna et al.~\cite{KorchemnaLSSX24} improved this tradeoff
with a polynomial-time algorithm producing width
$O(w\log w\log n)$ and an
$n^{\lfloor w\rfloor}\lVert H\rVert^{O(1)}$-time algorithm
producing width $O(w\log^2 w)$.
These algorithms construct a single decomposition according
to the ordinary FHTW objective.

A different line of work obtains stronger evaluation guarantees
by allowing different parts of the data to use different
decompositions. Marx~\cite{Marx2013TractableHypergraph}
introduced submodular width (SUBW) and proved that bounded
SUBW characterizes fixed-parameter tractability of CSP,
parameterized by query size, for recursively enumerable hypergraph classes
under the Exponential Time Hypothesis.
Bounded SUBW is strictly more general than bounded FHTW.
The algorithm exploits this additional flexibility by partitioning
instances into suitably uniform subinstances and using
decompositions adapted to them.

Abo Khamis, Ngo, and Suciu~\cite{AboKhamisNgoSuciu2017}
developed PANDA, which translates proofs of Shannon-type
inequalities into query-evaluation algorithms.
Their framework incorporates degree constraints, which include
relation cardinality bounds and functional dependencies as
special cases, through degree-aware versions of FHTW and SUBW.
It supports both evaluation using a single decomposition and evaluation combining multiple
decompositions. PANDAExpress~\cite{AboKhamisNgoSuciu2026}
subsequently simplified this approach and improved its evaluation
overhead through a new data-dependent partitioning procedure.
The tutorial of Abo Khamis, Ngo, and
Suciu~\cite{AboKhamisNgoSuciu2026b} presents these approaches
as static and adaptive query plans: a static plan uses one fixed
decomposition, potentially selected using input statistics,
whereas an adaptive plan can distribute computation across
multiple decompositions.

Scarcello, Greco, and Leone~\cite{ScarcelloGrecoLeone2007}
used relation sizes and other statistics to estimate plan costs in the context of ordinary hyper treewidth-based decomposition.
For each fixed $k$, they showed that suitable cost functions can be
minimized exactly in polynomial time over normal-form hypertree
decompositions of ordinary hypertree width at most $k$. We study families of weighted hypergraphs whose IFHTW is bounded by
a fixed constant and seek a single tree decomposition whose weighted
width approximates the optimum. Such families can have unbounded
ordinary hypertree width.

Degree-aware FHTW already supports selecting a single fixed
decomposition using cardinality bounds.
Our focus is on the structural and approximation properties
of the normalized cardinality-based objective.
How differently can FHTW and IFHTW rank optimal decompositions?
Does weighting change the classes that admit bounded-width
decompositions? Can the approximation guarantees available
for ordinary FHTW extend to IFHTW?
Finally, can a suitable weighted decomposition be constructed
in polynomial time with a guarantee independent of the ratio
between the largest and smallest positive costs?
These questions concern the quality and computational complexity
of decomposition selection, complementing the evaluation
guarantees supplied by the degree-aware framework.

\mypara{Contributions:}
We address these questions through four contributions.
First, \emph{we show that a tree decomposition that is optimized for FHTW may be far from optimal for IFHTW, and vice versa}. We show this by constructing a family of weighted hypergraphs on which every FHTW-optimal tree decomposition is worse than every
IFHTW-optimal tree decomposition by an arbitrarily large factor
when measured by IFHTW. On the same family, the reverse holds
when measured by FHTW.
More precisely, for each $(H,\mathbf c)$ in this family, let $D_1$ be any FHTW-optimal decomposition and $D_2$ any IFHTW-optimal decomposition, both ratios
$\operatorname{width}_{\rho^*_{H,\mathbf c}}(D_1)/
  \operatorname{width}_{\rho^*_{H,\mathbf c}}(D_2)$ and
$\operatorname{width}_{\rho_H^*}(D_2)/
  \operatorname{width}_{\rho_H^*}(D_1)$
grow without bound along the family. These examples show that minimizing ordinary FHTW
can lead to arbitrarily worse instance-weighted width, and hence
substantially weaker cardinality-sensitive execution bounds.
This motivates selecting decompositions according to the
instance-weighted objective. See Section~\ref{sec:Choices} for the formal statement (Theorem~\ref{thm:decomposition-separation}) and the construction used in its proof.

\begin{figure}[t]
\centering
\begin{tikzpicture}[line width=0.8pt, font=\small]
    \draw (0,0) ellipse (3.3cm and 2.2cm);
    \node at (0,1.8) {$\operatorname{isubw}$};

    \draw (-0.8,-0.15) ellipse (1.65cm and 1.55cm);
    \draw ( 0.8,-0.15) ellipse (1.65cm and 1.55cm);
    \node at (-1.5,-0.15) {$\operatorname{ifhtw}$};
    \node at ( 1.5,-0.15) {$\operatorname{subw}$};

    \draw (0,-0.15) ellipse (0.6cm and 0.7cm);
    \node at (0,-0.15) {$\operatorname{fhtw}$};
\end{tikzpicture}
\caption{Relationships between bounded-width classes of weighted hypergraphs. Each region represents families on which the indicated measure is bounded.}
\label{fig:bounded-width-classes-1}
\end{figure}
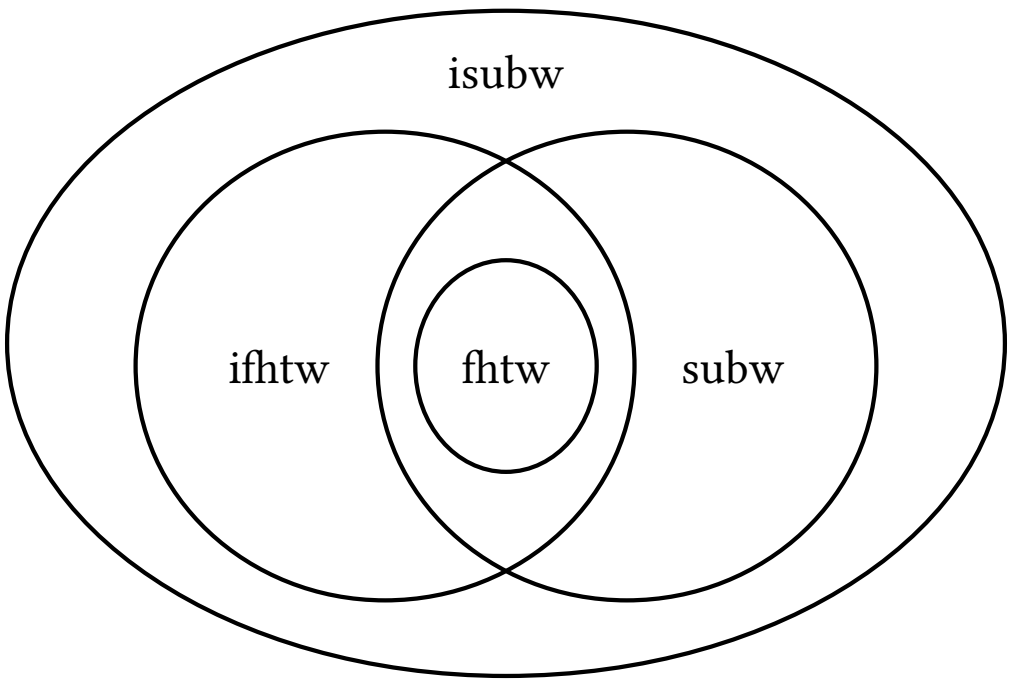

Second, \emph{we establish that classes of problems with bounded IFHTW, bounded FHTW, bounded submodular width, and bounded instance-weighted submodular width, have a strict inclusion hierarchy}, as summarized in
Figure~\ref{fig:bounded-width-classes-1}.
The strict containment of the bounded-FHTW class in the
bounded-submodular-width class is already known from
Marx's work~\cite{Marx2013TractableHypergraph}.
Our constructions show that bounded IFHTW and bounded submodular
width are incomparable, and that their intersection strictly
contains the bounded-FHTW class. Moreover, their union is strictly
contained in the bounded-instance-weighted-submodular-width class.
In particular, we identify families with bounded IFHTW but
unbounded FHTW. This separation requires an unbounded ratio between the logarithms of the largest and smallest relation cardinalities, i.e., an unbounded $c_{\max}/c_{\min}$, since a bounded
ratio makes IFHTW and FHTW equivalent up to a constant factor. Section~\ref{sec:Separation_short} summarizes the inclusions and separations, and Appendix~\ref{app:separations} gives the constructions and proofs.

Third, \emph{
we show that constant-factor approximation of IFHTW is computationally intractable even when IFHTW is itself bounded by a constant}.  For FHTW, the approximation algorithm runs in polynomial time for every
fixed bound on the FHTW and returns a tree decomposition whose
width is bounded by a function of the FHTW, so  bounded-FHTW instances of Boolean conjunctive queries can be evaluated in polynomial time~\cite{Marx2010}.
For IFHTW, we study the analogous problem of finding a single tree
decomposition when both the approximation factor and the running-time
exponent may depend on the optimal IFHTW.
However, assuming the Small Set Expansion Hypothesis and $P\neq NP$, we show that no algorithm can approximate IFHTW within a factor of $f(w')$ in time $n^{g(w')}$, for any computable functions $f$ and $g$
depending only on the optimal IFHTW $w'$, where $n$ is the number
of vertices. This hardness result clarifies the connection with the work of Joglekar, Puttagunta, and R\'e~\cite{JPR16} on aggregations and joins over annotated relations (AJAR). They use the bag-cost coefficients $\log_{\mathrm{IN}} |N_e|$, where
$\mathrm{IN}=\sum_e |N_e|$, which differ from ours by a common
factor on each instance and therefore yield the same optimal
decompositions. Their approximation discussion invokes Marx's algorithm~\cite{Marx2010}, whose guarantee depends on FHTW. Our lower bound shows why IFHTW cannot replace FHTW in both the approximation factor and the running-time exponent when the $c_{\max}/c_{\min}$ is unbounded. See Section~\ref{sec:hardness} for the formal statement (Theorem~\ref{thm:ifhtw-inapproximability}) and the reduction used in its proof.

Fourth, \emph{we give a polynomial-time $\mathcal{O}(\log^2 n)$-approximation
algorithm for IFHTW whose guarantee is independent of
$c_{\max}/c_{\min}$}.
Theorem~\ref{thm:ifhtw-approximation} shows that, given $H$,
$\mathbf c$, and a threshold $\omega'>0$, the algorithm either
constructs a tree decomposition of instance-weighted width at most
$\mathcal{O}(\omega'\log^2 n)$ or correctly concludes that
$\operatorname{ifhtw}(H,\mathbf c)>\omega'$.
Korchemna et al.~\cite{KorchemnaLSSX24} give a polynomial-time
$\mathcal{O}(\log n\log w)$-approximation algorithm for ordinary
FHTW, where threshold $w \geq \operatorname{fhtw}(H)$.
However, directly extending their separator-based framework
to IFHTW introduces a dependence on the edge-cost ratio $c_{\min}/c_{\max}$.
Specifically, the weighted analogue of the lower-bound argument
in their Lemma~5.9 introduces the factor $c_{\min}/c_{\max}$,
which can be arbitrarily close to zero.
We overcome this obstacle using the cost-flooring procedure in
Lemma~\ref{lem:cost-flooring}. It raises very small normalized
costs while increasing the fractional edge-cover cost of the
separator being rounded by at most a factor of two.
This bounds the resulting logarithmic term in the separator
analysis by $\mathcal{O}(\log n)$, removing the dependence on
the cost ratio and yielding the overall
$\mathcal{O}(\log^2 n)$ approximation. Section~\ref{sec:approximation} outlines the algorithm and compares
the evaluation bound obtained from our single tree decomposition
with that of PANDAExpress~\cite{AboKhamisNgoSuciu2026}.
Appendix~\ref{app:approximation} gives the full proof of
Theorem~\ref{thm:ifhtw-approximation}.

\section{Preliminaries and Notation}
\setlength{\parindent}{2em}
\setlength{\parskip}{0pt}

\label{sec:prelims}

\noindent \textbf{Hypergraphs.}
A \emph{hypergraph} is a pair $H=(V(H),E(H))$, consisting of a set
$V(H)$ of vertices and a set $E(H)$ of subsets of $V(H)$, called the
\emph{hyperedges} of $H$. We always assume that hypergraphs have no isolated
vertices. For $X\subseteq V(H)$, the subhypergraph of $H$ induced by $X$ is
$
  H[X] := \bigl(X,\{e\cap X:e\in E(H)\}\bigr).
$
We write $H\setminus X:=H[V(H)\setminus X]$. The \emph{primal graph}, or
\emph{Gaifman graph}, of $H$ is the graph
$
  \underline{H}
  :=
  \bigl(V(H),
  \{\{u,v\}:u\neq v\text{ and }\{u,v\}\subseteq e
  \text{ for some }e\in E(H)\}\bigr).
$
Throughout this paper, we assume that the input hypergraph $H$
is connected and has no isolated vertices.

\medskip\noindent\textbf{Relational Instances and Edge Costs.}
Let
$
Q(\mathbf R)=\mathop{\bowtie}_{e\in E(H)}R_e
$
be a natural join query with hypergraph $H$, where $R_e$ is
a relation on the attributes in $e$.
If any relation is empty, the query result is empty.
Otherwise, for every $e\in E(H)$, define
$
N_e:=|R_e|\geq1,
c_e:=\log_2 N_e.
$
The vector $\mathbf c=(c_e)_{e\in E(H)}$ is the
\emph{edge-cost vector} of the instance. 

Let $\lVert H\rVert := |V(H)| + |E(H)|$. We express the running times
of our algorithms in terms of $\lVert H\rVert$ and the edge-cost
vector $\mathbf c$.

An edge has cost zero precisely when its relation contains
a single tuple. In this case, we substitute the fixed values
into the remaining relations, discard inconsistent tuples,
remove the fixed attributes from their schemas, and discard
the singleton relation. We repeat this process whenever a
new singleton relation arises; if any relation becomes empty,
the query result is empty. This preprocessing takes polynomial
time. We therefore restrict the subsequent discussion to
instances in which every relation contains at least two tuples.

\medskip\noindent\textbf{Fractional Edge Covers.}
Let $S\subseteq V(H)$.

\begin{definition}
A \emph{fractional edge cover} of $S$ is a function
$\gamma:E(H)\rightarrow\mathbb{R}_{\geq 0}$ satisfying
$
\sum_{\substack{e\in E(H)\\ v\in e}}\gamma(e)\geq 1
\ \text{for every }v\in S.
$
The \emph{unweighted fractional edge-cover number} of $S$ is
\begin{equation}
\label{eq:fractional-edge-cover}
\rho_H^*(S)
\mathrel{:=}
\min_{\gamma:E(H)\rightarrow\mathbb{R}_{\geq 0}}
\left\{
\sum_{e\in E(H)}\gamma(e)
\;\middle|\;
\sum_{\substack{e\in E(H)\\ v\in e}}\gamma(e)\geq 1
\text{ for every }v\in S
\right\}.
\end{equation}
\end{definition}

The definition of a fractional edge cover extends to a function
$x:V(H)\rightarrow[0,1]$ by replacing the covering constraints with
$
\sum_{\substack{e\in E(H)\\ v\in e}}\gamma(e)\geq x(v)
\ \text{for every }v\in V(H).
$
We denote the minimum unweighted cost of such a cover by $\rho_H^*(x)$.

\medskip\noindent\textbf{Normalized Weighted Fractional Edge Covers.}
Let $\mathbf c=(c_e)_{e\in E(H)}$ be a nonnegative edge-cost vector.
To compare weighted cover costs with the unweighted objective,
assume
$
c_{\max}:=\max_{e\in E(H)}c_e>0,
\
\bar c_e:=\frac{c_e}{c_{\max}}.
$

\begin{definition}[Normalized weighted fractional edge-cover number]
\label{def:normalized-weighted-fec}
For $S\subseteq V(H)$, define
\begin{equation}
\label{eq:normalized-weighted-fec-set}
\rho^*_{H,\mathbf c}(S)
\mathrel{:=}
\min_{\gamma:E(H)\rightarrow\mathbb{R}_{\geq 0}}
\left\{
\sum_{e\in E(H)}\bar c_e\gamma(e)
\;\middle|\;
\sum_{\substack{e\in E(H)\\ v\in e}}\gamma(e)\geq 1
\text{ for every }v\in S
\right\}.
\end{equation}
For a function $x:V(H)\rightarrow[0,1]$, define
\begin{equation}
\label{eq:normalized-weighted-fec-function}
\rho^*_{H,\mathbf c}(x)
\mathrel{:=}
\min_{\gamma:E(H)\rightarrow\mathbb{R}_{\geq 0}}
\left\{
\sum_{e\in E(H)}\bar c_e\gamma(e)
\;\middle|\;
\sum_{\substack{e\in E(H)\\ v\in e}}\gamma(e)\geq x(v)
\text{ for every }v\in V(H)
\right\}.
\end{equation}
\end{definition}

\medskip\noindent\textbf{The AGM Bound.}
For the relation cardinalities and costs defined above,
let $N_{\max}:=\max_e N_e>1$.
For a fractional edge cover $\gamma$ attaining
$\rho^*_{H,\mathbf c}(S)$, the AGM bound gives
\begin{equation}
\label{eq:weighted-agm}
\left|\pi_S(Q(\mathbf R))\right|
\leq
\prod_{e\in E(H)}N_e^{\gamma(e)}
=
2^{\sum_{e\in E(H)}c_e\gamma(e)}
=
N_{\max}^{\rho^*_{H,\mathbf c}(S)}.
\end{equation}

\medskip\noindent\textbf{Tree Decompositions and Width Measures.}

\begin{definition}[Tree decomposition]
A \emph{tree decomposition} of a hypergraph \(H\) is a pair
\((T,\beta)\), where \(T\) is a tree and
\(\beta:V(T)\rightarrow 2^{V(H)}\) assigns to every node
\(t\in V(T)\) a set \(\beta(t)\subseteq V(H)\), called a \emph{bag},
such that the following conditions hold:
\begin{enumerate}
    \item[\emph{(i)}]
    For every \(v\in V(H)\), the set
    $
    \{t\in V(T):v\in\beta(t)\}
    $
    induces a nonempty connected subtree of \(T\).

    \item[\emph{(ii)}]
    For every \(e\in E(H)\), there exists a node \(t\in V(T)\)
    such that \(e\subseteq\beta(t)\).
\end{enumerate}
\end{definition}

Following the width-function framework of Adler~\cite{Adler2006}, let
$
g:2^{V(H)}\rightarrow\mathbb{R}_{\geq 0}
$
be a function assigning a nonnegative real number to every subset of
\(V(H)\). The \emph{\(g\)-width} of a tree decomposition \((T,\beta)\)
is
$
\operatorname{width}_g(T,\beta)
\mathrel{:=}
\max_{t\in V(T)}g(\beta(t))
$, and the \(g\)-width of \(H\) is
$
\operatorname{width}_g(H)
\mathrel{:=}
\min_{(T,\beta)}
\operatorname{width}_g(T,\beta)
=
\min_{(T,\beta)}
\max_{t\in V(T)}g(\beta(t)),
$
where the minimum is taken over all tree decompositions of \(H\).
Thus, the \(g\)-width of \(H\) is obtained by minimizing, over all tree
decompositions, the maximum \(g\)-value of a bag.

\begin{definition}[Common width parameters]
For every nonempty $B\subseteq V(H)$, define
$s(B):=|B|-1$, and set $s(\emptyset):=0$.
The \emph{treewidth} of \(H\), denoted by
\(\operatorname{tw}(H)\), is its \(s\)-width:
$
\operatorname{tw}(H)
\mathrel{:=}
\operatorname{width}_s(H).
$

Let $\rho_H(B)$ be the integral edge-cover number of \(B\). The
\emph{generalized hypertree width} of \(H\), denoted by
\(\operatorname{htw}(H)\), is its \(\rho_H\)-width:
$
\operatorname{htw}(H)
\mathrel{:=}
\operatorname{width}_{\rho_H}(H).
$

The \emph{fractional hypertree width} of \(H\), denoted by
\(\operatorname{fhtw}(H)\), is its \(\rho_H^*\)-width:
$
\operatorname{fhtw}(H)
\mathrel{:=}
\operatorname{width}_{\rho_H^*}(H).
$
\end{definition}

We now use the normalized weighted cover cost as the bag-cost
function in the width framework.

\begin{definition}[Instance-weighted fractional hypertree width]
\label{def:instance-fhtw}
Let $H$ be a hypergraph and let $\mathbf c$ be a nonnegative
edge-cost vector with $c_{\max}>0$.
The \emph{instance-weighted fractional hypertree width} of $H$ is
$$
\operatorname{ifhtw}(H,\mathbf c)
\mathrel{:=}
\min_{(T,\beta)}
\max_{t\in V(T)}\rho^*_{H,\mathbf c}(\beta(t)),
$$
where the minimum is taken over all tree decompositions of $H$
and the normalized cover cost is defined in
Definition~\ref{def:normalized-weighted-fec}.
Equivalently, setting
$g_{\mathbf c}(B):=\rho^*_{H,\mathbf c}(B)$ gives
$
\operatorname{ifhtw}(H,\mathbf c)
=
\operatorname{width}_{g_{\mathbf c}}(H).
$
\end{definition}

Next we focus on Submodular Width and Instance-Weighted Submodular Width. A function $b:2^{V(H)}\rightarrow\mathbb R_{\geq 0}$ is
\emph{normalized} if $b(\emptyset)=0$, \emph{monotone} if
$b(X)\leq b(Y)$ whenever $X\subseteq Y$, and \emph{submodular} if
$
b(X)+b(Y)\geq b(X\cup Y)+b(X\cap Y)
\ \text{for all }X,Y\subseteq V(H).
$

\begin{definition}[Submodular width]
\label{def:subw}
Let $\mathcal S(H)$ be the class of normalized, monotone,
submodular functions $b:2^{V(H)}\rightarrow\mathbb R_{\geq 0}$
satisfying $b(e)\leq 1$ for every $e\in E(H)$.
The \emph{submodular width} of $H$~\cite{Marx2013TractableHypergraph}
is
$$
\operatorname{subw}(H)
\mathrel{:=}
\sup_{b\in\mathcal S(H)}\operatorname{width}_b(H)
=
\sup_{b\in\mathcal S(H)}
\min_{(T,\beta)}
\max_{t\in V(T)}b(\beta(t)).
$$
\end{definition}

The instance-weighted version replaces the unit edge bounds
with the normalized costs $\bar c_e=c_e/c_{\max}$.

\begin{definition}[Instance-weighted submodular width]
\label{def:instance-subw}
Let $\mathbf c$ be a nonnegative edge-cost vector with
$c_{\max}>0$, and let $\mathcal S(H,\mathbf c)$ be the class
of normalized, monotone, submodular functions
$b_c:2^{V(H)}\rightarrow\mathbb R_{\geq 0}$ satisfying
$
b_c(e)\leq\bar c_e
\ \text{for every }e\in E(H).
$
The \emph{instance-weighted submodular width} of $(H,\mathbf c)$ is
$$
\operatorname{isubw}(H,\mathbf c)
\mathrel{:=}
\sup_{b_c\in\mathcal S(H,\mathbf c)}\operatorname{width}_{b_c}(H)
=
\sup_{b_c\in\mathcal S(H,\mathbf c)}
\min_{(T,\beta)}
\max_{t\in V(T)}b_c(\beta(t)).
$$
\end{definition}

\medskip\noindent\textbf{\((A,B)\)-Separators.}
Let \(A,B\subseteq V(H)\).

\begin{definition}[$(A,B)$-separator]
An \emph{$(A,B)$-separator} in $H$ is a set
$S\subseteq V(H)$ such that no connected component of
$H\setminus S$ contains both a vertex of $A\setminus S$
and a vertex of $B\setminus S$.
Equivalently, there is no path in $H\setminus S$ connecting
a vertex of $A\setminus S$ to a vertex of $B\setminus S$.
\end{definition}

For two non-adjacent vertices \(a,b\in V(H)\), an
\((\{a\},\{b\})\)-separator is called an \emph{\((a,b)\)-separator}.

To define fractional separators, let
\(x:V(H)\rightarrow[0,1]\). For \(u,v\in V(H)\), define
\[
\operatorname{dist}_{H,x}(u,v)
\mathrel{:=}
\min_{\substack{P\text{ is a }u\text{--}v\\
                         \text{path in }H}}
\sum_{w\in V(P)}x(w),
\]
where the distance is \(+\infty\) if no \(u\)--\(v\) path exists, and
let
$
\operatorname{dist}_{H,x}^{*}(u,v)
\mathrel{:=}
\min\{\operatorname{dist}_{H,x}(u,v),1\}.
$

\begin{definition}[Fractional \((A,B)\)-separator]
A \emph{fractional \((A,B)\)-separator} in \(H\) is a function
$
x:V(H)\rightarrow[0,1]
$
satisfying
$
\operatorname{dist}_{H,x}^{*}(u,v)\geq 1
\
\text{for every }(u,v)\in A\times B.
$
\end{definition}

Note that if \(S\subseteq V(H)\) is an \((A,B)\)-separator, then its
characteristic function \(\mathbf 1_S\) is a fractional
\((A,B)\)-separator.

\section{Decomposition Choices under FHTW and IFHTW}
\label{sec:Choices}
In this section, we study how relation cardinalities affect the
choice of tree decomposition. We show that FHTW and IFHTW can favor
different optimal decompositions, with an arbitrarily large
multiplicative loss when a decomposition optimized for one measure
is evaluated under the other. We state this result formally below
and then present the construction and proof.

\begin{theorem}
\label{thm:decomposition-separation}
There exists a family of weighted hypergraphs $(H_r,\mathbf c_r)$
such that, for every choice of an FHTW-optimal tree decomposition
$D_{1,r}$ and an IFHTW-optimal tree decomposition
$D_{2,r}$, we have
\[
\operatorname{width}_{\rho_{H_r}^*}(D_{1,r})
<
\operatorname{width}_{\rho_{H_r}^*}(D_{2,r}),
\qquad
\operatorname{width}_{\rho^*_{H_r,\mathbf c_r}}(D_{2,r})
<
\operatorname{width}_{\rho^*_{H_r,\mathbf c_r}}(D_{1,r}).
\]
Moreover, both multiplicative gaps grow arbitrarily large:
\[
\frac{\operatorname{width}_{\rho_{H_r}^*}(D_{2,r})}
     {\operatorname{width}_{\rho_{H_r}^*}(D_{1,r})}
\longrightarrow\infty,
\qquad
\frac{\operatorname{width}_{\rho^*_{H_r,\mathbf c_r}}(D_{1,r})}
     {\operatorname{width}_{\rho^*_{H_r,\mathbf c_r}}(D_{2,r})}
\longrightarrow\infty
\qquad\text{as }r\to\infty.
\]
\end{theorem}

The first example provides intuition for the second, it shows two tree decompositions \(D_1=(T_1,\beta_1)\) and \(D_2=(T_2,\beta_2)\)
of the same hypergraph, under the same instance cost vector
\(\mathbf c\), such that
\[
\operatorname{width}_{\rho_{H}^*}(D_1)
<
\operatorname{width}_{\rho_{H}^*}(D_2),
\qquad
\operatorname{width}_{\rho^*_{H,\mathbf c}}(D_1)
>
\operatorname{width}_{\rho^*_{H,\mathbf c}}(D_2).
\]

\begin{example}
\label{ex:opposite-widths}
Let \(H\) have vertex set
\[
V(H)=\{s,t,A,B,C,A',B',C'\}
\]
and edge set
\[
E(H)=
\bigl\{
\{s,X\},\{t,X\},\{X,X'\}
:
X\in\{A,B,C\}
\bigr\}.
\]
Assign relation cardinality \(k\) to the six edges incident
to \(s\) or \(t\), and cardinality \(j\) to the three pendant
edges, where \(j\geq 2\) and \(k>j^2\).

Consider two tree decompositions of \(H\).
The first decomposition, \(D_1\), consists of the path of bags
$
\{s,t,A\}
-
\{s,t,B\}
-
\{s,t,C\},
$
with the bag \(\{X,X'\}\) attached to \(\{s,t,X\}\) for
each \(X\in\{A,B,C\}\).
The second decomposition, \(D_2\), consists of two adjacent bags
$
\{s,A,B,C\}
-
\{t,A,B,C\},
$
with all three pendant bags
\(\{A,A'\}\), \(\{B,B'\}\), and \(\{C,C'\}\)
attached to \(\{s,A,B,C\}\).

Every core bag of \(D_1\) has fractional edge-cover number
\(2\), whereas each core bag of \(D_2\) has fractional
edge-cover number \(3\). Every pendant bag has fractional
edge-cover number \(1\). Therefore,
$
\operatorname{width}_{\rho_{H}^*}(D_1)
=
2
<
3
=
\operatorname{width}_{\rho_{H}^*}(D_2).
$

Direct computation gives $
\operatorname{width}_{\rho^*_{H,\mathbf c}}(D_1)=2,
\operatorname{width}_{\rho^*_{H,\mathbf c}}(D_2)=1 +2\frac{\log_2 j}{\log_2 k}.
$
And
$
2\log_2 k
>
\log_2 k+2\log_2 j
$
where the strict inequality follows from \(k>j^2\).
Thus, \(D_1\) is preferable under fractional hypertree width,
whereas \(D_2\) is preferable under instance-weighted fractional
hypertree width.
\end{example}

Building on the previous example, we can construct a family of
hypergraphs by using pairwise disjoint vertex sets as building
blocks and varying how these sets are combined to form hyperedges. The following construction and its analysis establish Theorem~\ref{thm:decomposition-separation}.
\begin{example}[A family of hypergraphs]
\label{ex:hypergraph-family}
Fix integers \(m>n\geq 2\). Let
\[
A_1,\ldots,A_m,\quad A_1',\ldots,A_m',
\qquad
B_1,\ldots,B_n,\quad B_1',\ldots,B_n'
\]
be pairwise disjoint, nonempty vertex sets. Define a hypergraph
\(H\) with vertex set
\[
V(H)
\mathrel{:=}
\bigcup_{i=1}^{m}(A_i\cup A_i')
\;\cup\;
\bigcup_{\ell=1}^{n}(B_\ell\cup B_\ell').
\]

For every pair \(1\leq i\leq m\) and \(1\leq \ell\leq n\),
include the hyperedge \(A_i\cup B_\ell\).
In addition, include the pendant hyperedges \(A_i\cup A_i'\)
for every \(i\), and \(B_\ell\cup B_\ell'\) for every \(\ell\).
Thus,
\[
\begin{aligned}
E(H)\mathrel{:=}\;&
\bigl\{A_i\cup B_\ell:
       1\leq i\leq m,\ 1\leq \ell\leq n\bigr\}
\\
&{}\cup
\bigl\{A_i\cup A_i':1\leq i\leq m\bigr\}
\\
&{}\cup
\bigl\{B_\ell\cup B_\ell':1\leq \ell\leq n\bigr\}.
\end{aligned}
\]

For integer parameters \(q,k,j\geq 2\), assign the relation
cardinalities
\[
N_e=
\begin{cases}
q, & e=A_i\cup B_\ell,\\
j, & e=A_i\cup A_i',\\
k, & e=B_\ell\cup B_\ell'.
\end{cases}
\]
where \(2\leq j<k\), \(q\geq jk\) and \(j^{m-1}<k^{n-1}\).

Varying \(m,n\) and the underlying disjoint vertex sets gives
a family of hypergraphs.
\end{example}

\begin{observation}
\label{obs:complete-bipartite-fhtw}
Let $(H,\mathbf c)$ be the hypergraph from
Example~\ref{ex:hypergraph-family}, with integers $m>n\geq2$.
Then
\[
\operatorname{fhtw}(H)=n,
\qquad
\operatorname{ifhtw}(H,\mathbf c)
=\frac{m\log_2 j+\log_2 k}{\log_2 q}.
\]
\end{observation}

\begin{proof}
Let
$
A:=\bigcup_{i=1}^{m}A_i,
\
B:=\bigcup_{\ell=1}^{n}B_\ell.
$
Fix an arbitrary tree decomposition $(T,\beta)$ of $H$.
Delete all private vertices in $A_i'$ and $B_\ell'$ from
every bag. The resulting bags form a tree decomposition
of the core hypergraph with edges $A_i\cup B_\ell$.

Repeatedly delete any leaf whose bag is contained in its
neighbor's bag. If only one bag remains, it contains
$A\cup B$. Otherwise, choose a leaf $t$, its neighbor $p$,
and $v\in\beta(t)\setminus\beta(p)$.
By the property of tree decomposition, $v$ occurs only in
$\beta(t)$. Hence every core edge containing $v$ must be
contained in $\beta(t)$.

If $v\in A_i$, then $A_i\cup B\subseteq\beta(t)$, and if
$v\in B_\ell$, then $A\cup B_\ell\subseteq\beta(t)$.
Thus, every tree decomposition contains a bag containing
one of these two sets.

Their ordinary fractional edge-cover numbers are $n$ and $m$,
respectively. Therefore,
$
\operatorname{fhtw}(H)\geq\min\{m,n\}=n.
$

Under $q\geq jk$, their weighted fractional edge-cover costs are
$
\rho^*_{H,\mathbf c}(A_i\cup B)
=\frac{\log_2 j}{\log_2 q}
+n\frac{\log_2 k}{\log_2 q}
$
and
$
\rho^*_{H,\mathbf c}(A\cup B_\ell)
=m\frac{\log_2 j}{\log_2 q}
+\frac{\log_2 k}{\log_2 q}.
$
Consequently,
$
\operatorname{ifhtw}(H,\mathbf c)
\geq
\min\left\{
\frac{\log_2 j+n\log_2 k}{\log_2 q},
\frac{m\log_2 j+\log_2 k}{\log_2 q}
\right\}.
$
And since $j^{m-1}<k^{n-1}$,
$
\operatorname{ifhtw}(H,\mathbf c)
\geq\frac{m\log_2 j+\log_2 k}{\log_2 q}.
$

To obtain matching upper bounds, we construct two tree
decompositions $D_1$ and $D_2$.
Construct $D_1$ by arranging the bags
$B\cup A_1,\ldots,B\cup A_m$ along a path in this order.
Attach every pendant bag $B_\ell\cup B_\ell'$ to the first
bag $B\cup A_1$, and attach each pendant bag $A_i\cup A_i'$
to $B\cup A_i$.

Construct $D_2$ by arranging the bags
$A\cup B_1,\ldots,A\cup B_n$ along a path in this order.
Attach every pendant bag $A_i\cup A_i'$ to the first bag
$A\cup B_1$, and attach each pendant bag $B_\ell\cup B_\ell'$
to $A\cup B_\ell$.
Both constructions are valid tree decompositions of $H$.

Every core bag of $D_1$ has ordinary fractional edge-cover
number $n$, and every pendant bag has cover number $1$.
Hence,
$
\operatorname{fhtw}(H)=n.
$

Every core bag of $D_2$ has weighted fractional edge-cover
cost $(m\log_2 j+\log_2 k)/\log_2 q$.
The pendant bags have costs $\log_2 j/\log_2 q$ or
$\log_2 k/\log_2 q$, neither of which exceeds this value.
Therefore,
$
\operatorname{ifhtw}(H,\mathbf c)
=\frac{m\log_2 j+\log_2 k}{\log_2 q}.
$
\end{proof}

\begin{observation}
For every integer \(r\geq 2\), consider the hypergraph \(H_r\)
obtained from Example~\ref{ex:hypergraph-family} by setting
$
m=r^2,
\
n=r,
\
j=2,
\
k=2^{r^2},
\
q\geq jk.
$
Every IFHTW-optimal tree decomposition
$D_2=(T_2,\beta_2)$ and every FHTW-optimal tree decomposition
$D_1=(T_1,\beta_1)$ satisfy
\[
\frac{\operatorname{width}_{\rho_{H_r}^*}(D_2)}
     {\operatorname{width}_{\rho_{H_r}^*}(D_1)}
\geq r,
\qquad
\frac{\operatorname{width}_{\rho^*_{H_r,\mathbf c}}(D_1)}
     {\operatorname{width}_{\rho^*_{H_r,\mathbf c}}(D_2)}
\geq
\frac{r^3+1}{2r^2}
\geq \frac r2.
\]
Consequently, both ratios are unbounded.
\end{observation}

\begin{proof}
The chosen parameters satisfy $2\leq j<k$ and
$j^{m-1}=2^{r^2-1}<2^{r^2(r-1)}=k^{n-1}$.
Write $A:=\bigcup_{i=1}^{m}A_i$ and
$B:=\bigcup_{\ell=1}^{n}B_\ell$.

Let $\widehat D_2$ be any IFHTW-optimal tree decomposition.
By the leaf argument in the proof of
Observation~\ref{obs:complete-bipartite-fhtw}, its pruned core
decomposition has a leaf whose bag $X_2$ contains $A\cup B_\ell$
for some $\ell$.  The fractional edge-cover number of this leaf bag therefore satisfies
$
\rho_{H_r}^*(X_2)
\geq \rho_{H_r}^*(A\cup B_\ell)
= m = r^2.
$
Since the corresponding bag of $\widehat D_2$ contains $X_2$, we have
$
\operatorname{width}_{\rho_{H_r}^*}(\widehat D_2) \geq r^2.
$

Similarly, let $\widehat D_1$ be any FHTW-optimal tree decomposition.
By the same leaf argument, its pruned core decomposition has a leaf
whose bag $X_1$ contains $A_i\cup B$ for some $i$. The weighted fractional edge-cover cost of this leaf bag therefore
satisfies
$
\rho_{H_r,\mathbf c}^*(X_1)
\geq \rho_{H_r,\mathbf c}^*(A_i\cup B)
= \frac{\log_2 j+n\log_2 k}{\log_2 q}
= \frac{r^3+1}{\log_2 q}.
$
Since the corresponding bag of $\widehat D_1$ contains $X_1$, we have
$
\operatorname{width}_{\rho_{H_r,\mathbf c}^*}(\widehat D_1)
\geq \frac{r^3+1}{\log_2 q}.
$

Since $\widehat D_1$ has fractional hypertree width $r$ and
$\widehat D_2$ has instance-weighted fractional hypertree width
$2r^2/\log_2 q$, the two lower bounds give
$$
\frac{\operatorname{width}_{\rho_{H_r}^*}(\widehat D_2)}
     {\operatorname{width}_{\rho_{H_r}^*}(\widehat D_1)}
\geq \frac{r^2}{r}=r
\ and \
\frac{\operatorname{width}_{\rho_{H_r,\mathbf c}^*}(\widehat D_1)}
     {\operatorname{width}_{\rho_{H_r,\mathbf c}^*}(\widehat D_2)}
\geq
\frac{(r^3+1)/\log_2 q}{2r^2/\log_2 q}
=
\frac{r^3+1}{2r^2}
\geq \frac r2.
$$
Thus both ratios tend to infinity as $r\to\infty$.
\end{proof}

\section{Inclusion Hierarchy and Separations}
\label{sec:Separation_short}

\begin{figure}[tb]
  \centering
  \begin{tikzpicture}[font=\footnotesize]
    \draw[rounded corners] (-4.25,-1.18) rectangle (4.25,1.67);
    \draw (-1.45,0) ellipse (2.55 and 1);
    \draw[dashed] (1.45,0) ellipse (2.55 and 1);

    \node at (0,1.32)
      {\textsc{isubw}\quad
       Obs.~\ref{obs:bounded-isubw-unbounded-subw-ifhtw}};
    \node[align=center] at (-2.45,0)
      {\textsc{ifhtw}\\
       Obs.~\ref{obs:bounded-ifhtw-unbounded-subw}};
    \node[align=center] at (2.45,0)
      {\textsc{subw}\\
       Obs.~\ref{obs:bounded-subw-unbounded-ifhtw}};
    \node at (0,0.40)
      {Obs.~\ref{obs:bounded-ifhtw-subw-unbounded-fhtw}};
    \node[draw,rounded corners,inner sep=2pt] at (0,-0.24)
      {\textsc{fhtw}};
  \end{tikzpicture}
  \caption{Bounded-width classes. Each observation gives a family
    in the region where its number appears.}
  \Description{The bounded-IFHTW and bounded-SUBW classes overlap.
    Their intersection strictly contains the bounded-FHTW class,
    and their union is strictly contained in the bounded-ISUBW class.}
  \label{fig:bounded-width-classes-2}
\end{figure}
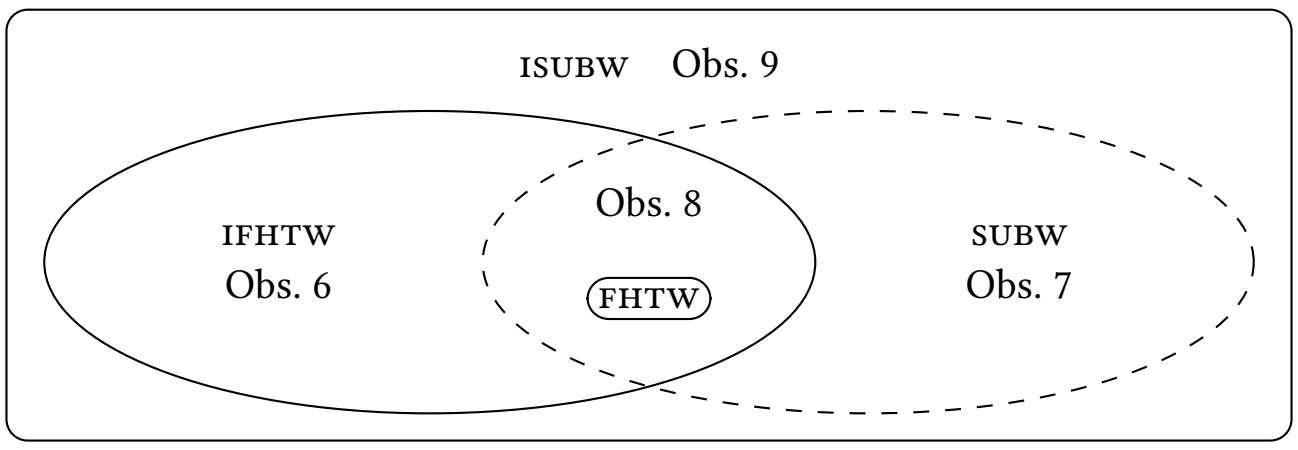

In this section, we outline the arguments for the inclusions and
separations among the four bounded-width classes shown in
Figure~\ref{fig:bounded-width-classes-1}.
Figure~\ref{fig:bounded-width-classes-2} shows the same diagram
with the observation numbers added. Each cited observation gives
a family of weighted hypergraphs in the indicated region.
Appendix~\ref{app:separations} gives the full constructions and proofs.

\mypara{Inclusions.}
We first compare FHTW and IFHTW.

\begin{restatedobservation}{obs:width-comparison}
For every hypergraph $H$ with a positive edge-cost vector
$\mathbf c$, we have
$$
\frac{c_{\min}}{c_{\max}}\operatorname{fhtw}(H)
\leq \operatorname{ifhtw}(H,\mathbf c)
\leq \operatorname{fhtw}(H).
$$
\end{restatedobservation}

Thus, bounded FHTW implies bounded IFHTW, and the converse holds
whenever $c_{\max}/c_{\min}$ is bounded across the family.

\begin{restatedobservation}{obs:isubw-at-most-ifhtw}
For every $b_c\in\mathcal S(H,\mathbf c)$ and $S\subseteq V(H)$,
we have $b_c(S)\leq\rho^*_{H,\mathbf c}(S)$. Consequently,
$\operatorname{isubw}(H,\mathbf c)\leq\operatorname{ifhtw}(H,\mathbf c)$.
\end{restatedobservation}

Taking $\mathbf c=\mathbf 1$ gives
$\operatorname{subw}(H)\leq\operatorname{fhtw}(H)$.
Moreover, $\mathcal S(H,\mathbf c)\subseteq\mathcal S(H)$ implies
$\operatorname{isubw}(H,\mathbf c)\leq\operatorname{subw}(H)$.
Marx~\cite{Marx2013TractableHypergraph} showed that the bounded-FHTW
class is strictly contained in the bounded-SUBW class.

\mypara{Separations.}
We first show that bounded IFHTW and bounded SUBW are incomparable.
For one direction, we take a family of cliques and assign low costs
to the edges of a minimum edge cover.

\begin{restatedobservation}{obs:bounded-ifhtw-unbounded-subw}
There exists a family of weighted hypergraphs with bounded IFHTW
and unbounded submodular width.
\end{restatedobservation}

For the reverse direction, we start with Marx's family of hypergraphs
with bounded submodular width and unbounded
FHTW~\cite{Marx2013TractableHypergraph}. Assigning uniform edge costs
makes IFHTW equal to FHTW on this family.

\begin{restatedobservation}{obs:bounded-subw-unbounded-ifhtw}
There exists a family of weighted hypergraphs with bounded
submodular width and unbounded IFHTW.
\end{restatedobservation}

We next consider the intersection of these two classes. The
inclusions above show that every family with bounded FHTW belongs
to the intersection. To show that the containment is strict, we
assign low costs to the large hyperedges in Marx's
construction~\cite{Marx2009TruthTables}.

\begin{restatedobservation}{obs:bounded-ifhtw-subw-unbounded-fhtw}
There exists a family of weighted hypergraphs with bounded IFHTW
and bounded submodular width, but unbounded FHTW.
\end{restatedobservation}

Finally, consider the union of the bounded-IFHTW and bounded-SUBW
classes. The inclusions above show that this union is contained in
the bounded-ISUBW class. To witness strict containment, we join a
clique to Marx's hypergraph by a bridge and assign edge costs so
that only ISUBW remains bounded.

\begin{restatedobservation}{obs:bounded-isubw-unbounded-subw-ifhtw}
There exists a family of weighted hypergraphs with bounded
instance-weighted submodular width, but unbounded submodular width
and unbounded IFHTW.
\end{restatedobservation}
Appendix~\ref{app:separations} gives the constructions and proofs.

\section{Hardness of Approximation}
\label{sec:hardness}
In this section, we first prove that compute exact IFHTW is NP-hard. 
Given a hypergraph \(H\) and a rational threshold \(w\geq 1\),
deciding whether \(\operatorname{fhtw}(H)\leq w\) is
NP-hard \cite{Marx2010}. This remains NP-hard even when the
threshold is fixed at \(w=2\) \cite{FischlGP2018}.

This hardness extends directly to instance-weighted fractional
hypertree width. Indeed, assigning unit cost to every edge gives
$
\operatorname{ifhtw}(H,\mathbf 1)
=
\operatorname{fhtw}(H).
$
Thus, setting \(\mathbf c=\mathbf 1\) and \(w'=w\) yields
a polynomial-time reduction from deciding whether
\(\operatorname{fhtw}(H)\leq w\) to deciding whether
\(\operatorname{ifhtw}(H,\mathbf c)\leq w'\).
Consequently, the latter problem is NP-hard even when
\(w'=2\) and every edge has unit cost.

The NP-hardness of computing instance-weighted fractional hypertree width exactly motivates the study of approximation algorithms. Next, we investigate the limits of such approximations. For ordinary fractional hypertree width, the algorithms of
Marx~\cite{Marx2010} and
Korchemna et al.~\cite{KorchemnaLSSX24}
provide approximation guarantees depending only on the optimum
width $w$, while running in polynomial time for every fixed $w$.
This motivates asking whether instance-weighted fractional
hypertree width admits an analogous $f(w')$-approximation
algorithm with running time $n^{g(w')}$, where
$w'=\operatorname{ifhtw}(H,\mathbf c)$.
In this section, we show that, assuming the Small Set Expansion
Hypothesis (SSEH) and $P\neq NP$, no such algorithm exists in
general when the edge-cost ratio is unrestricted.

Our starting point is the following hardness result for
treewidth.

\begin{theorem}[{Corollary of \cite[Theorem~1.1]{WAPL14}}]
\label{thm:treewidth-inapproximability}
Assume SSEH and $P\neq NP$.
For every fixed constant $C\geq1$, there is no algorithm
that, given a graph $H$, runs in time
$\lVert H\rVert^{O(1)}$ and returns a tree decomposition
$D=(T,\beta)$ satisfying
$\max_{a\in V(T)}|\beta(a)|-1\leq Cw$,
where $w=\operatorname{tw}(H)$.
\end{theorem}

In particular, assuming SSEH and $P\neq NP$, treewidth
cannot be approximated within any fixed constant factor
in polynomial time.
As noted by Korchemna et al.~\cite{KorchemnaLSSX24},
fractional hypertree width inherits the following
inapproximability consequence. For any graph $H$ without
isolated vertices and any bag $B$, we have
$|B|/2\leq\rho_H^*(B)\leq|B|$.
Consequently,
$(\operatorname{tw}(H)+1)/2
\leq\operatorname{fhtw}(H)
\leq\operatorname{tw}(H)+1$.
If a polynomial-time algorithm returned a tree decomposition
whose maximum fractional edge-cover cost were at most
$C\operatorname{fhtw}(H)$, its treewidth would be at most
$2C(\operatorname{tw}(H)+1)-1
\leq4C\operatorname{tw}(H)$.
Thus, a polynomial-time constant-factor approximation
for fractional hypertree width would yield one for
treewidth, contradicting
Theorem~\ref{thm:treewidth-inapproximability}.
\begin{Corollary}
\label{thm:fhtw-inapproximability}
Assume SSEH and $P\neq NP$.
For every fixed constant $C\geq1$, there is no algorithm
that, given a hypergraph $H$, runs in time
$\lVert H\rVert^{O(1)}$ and returns a tree decomposition
$D=(T,\beta)$ satisfying
$\max_{a\in V(T)}\rho_H^*(\beta(a))\leq Cw$,
where $w=\operatorname{fhtw}(H)$.
\end{Corollary}

We obtain the following consequence for instance-weighted
fractional hypertree width. Here, the input consists of the query hypergraph and its edge costs.

\begin{theorem}
\label{thm:ifhtw-inapproximability}
Assume SSEH and $P\neq NP$.
For any computable functions $f$ and $g$
depending only on $w'$, there is no algorithm that,
given a hypergraph $H$ with normalized positive rational
edge costs $\mathbf c$, runs in time $n^{g(w')}$ and returns
a tree decomposition $D=(T,\beta)$ satisfying
$\max_{a\in V(T)}\rho^*_{H,\mathbf c}(\beta(a))\leq f(w')w'$,
where $w'=\operatorname{ifhtw}(H,\mathbf c)$
and $n:=|V(H)|$.
\end{theorem}

Before presenting the reduction, we show how to transform a
hypergraph $H$ of fractional hypertree width $w$ into a weighted
hypergraph $(G,\mathbf c)$ with $\operatorname{ifhtw}(G,\mathbf c)  
= \max\{w/t,1\}$.

\begin{observation}
\label{obs:normalized-width-one}
Let $H$ be a hypergraph with $\operatorname{fhtw}(H)=w$,
and let $t\geq1$.
Construct $G$ by choosing $v\in V(H)$ and adding a new vertex
$v'$ together with the edge $e_0=\{v,v'\}$.
Assign normalized costs $c_{e_0}:=1$ and $c_e:=1/t$
for every $e\in E(H)$.
Then $\operatorname{ifhtw}(G,\mathbf c)  
= \max\{w/t,1\}$. 
\end{observation}

\begin{proof}
Take a tree decomposition of $H$ of fractional hypertree width
$w$. Attach a new leaf bag $\{v,v'\}$ to a bag containing $v$,
obtaining a valid tree decomposition of $G$.

Consider an original bag $B$. If $v\notin B$, then $e_0$
covers no vertex of $B$, so
$\rho^*_{G,\mathbf c}(B)=\rho^*_H(B)/t$.
If $v\in B$, then $e_0$ covers only $v$ within $B$.
Any original edge containing $v$ provides at least the same
coverage and has cost $1/t\leq1$.
Therefore, an optimal fractional cover of $B$ can be chosen
with zero weight on $e_0$, and again
$\rho^*_{G,\mathbf c}(B)=\rho^*_H(B)/t$.
Let $B_0:=\{v,v'\}$ denote the new bag.
Since $v'$ is covered only by $e_0$, we have
$\rho^*_{G,\mathbf c}(B_0)=1$.
Thus, the constructed decomposition gives
$\operatorname{ifhtw}(G,\mathbf c)
\leq\max\{\rho^*_{G,\mathbf c}(B_0),w/t\}
=\max\{1,w/t\}$.

Moreover, let $D'$ be a tree decomposition of $G$ attaining
$w':=\operatorname{ifhtw}(G,\mathbf c)$.
A bag containing $v'$ has weighted fractional edge-cover
number at least $1$, because only $e_0$ covers $v'$.
Hence $w'\geq1$.

Remove $v'$ from every bag of $D'$ to obtain a tree
decomposition $D$ of $H$.
By the covering argument above, every bag $B$ of $D'$
satisfies
\[
\rho_H^*(B\setminus\{v'\})
=
t\,\rho^*_{G,\mathbf c}(B\setminus\{v'\})
\leq
t\,\rho^*_{G,\mathbf c}(B)
\leq tw'.
\]
Thus, $\operatorname{width}_{\rho_H^*}(D)\leq tw'$.
Since $w$ is the minimum width over all tree decompositions
of $H$, we have $w\leq\operatorname{width}_{\rho_H^*}(D)\leq tw'$,
and therefore $w'\geq w/t$.
Combining the two lower bounds with the upper bound yields
$\operatorname{ifhtw}(G,\mathbf c)=\max\{1,w/t\}$.
\end{proof}

We now describe the reduction. Assume, for a contradiction,
that an algorithm $\mathcal A(G,\mathbf c)$ exists that,
given a hypergraph $G$ with normalized positive rational
edge costs $\mathbf c$, runs in time $n^{g(w')}$ and returns
a tree decomposition $D'=(T',\beta')$ satisfying
$\max_{a\in V(T')}\rho^*_{G,\mathbf c}(\beta'(a))
\leq f(w')w'$, where $w':=\operatorname{ifhtw}(G,\mathbf c)$.

For each fixed algorithm $\mathcal A$ satisfying this
guarantee, there exists a polynomial $r$ such that, on every
instance with $w'=1$, $\mathcal A$ terminates within $r(n)$
steps and returns a decomposition whose maximum weighted
bag cost is at most $f(1)$.
Such a polynomial exists because $g(1)$ is a fixed finite
constant. We fix one such $r$ corresponding to $\mathcal A$,
including any constant factors in its running-time bound.
The polynomial $r$ is fixed independently of the input
and is not computed from $\mathcal A$ during the reduction.

Using this fixed $\mathcal A$ and its corresponding
polynomial $r$, we define an algorithm $\mathcal B(H)$
for approximating the ordinary fractional hypertree width
of an unweighted hypergraph $H$.
In the following construction, initialize $t:=2$.

\begin{enumerate}
\item Choose $v\in V(H)$ and construct $G$ by adding a new
vertex $v'$ and the edge $e_0=\{v,v'\}$.
Assign costs $c_{e_0}:=1$ and $c_e:=1/t$ for every
$e\in E(H)$.

\item Run $\mathcal A(G,\mathbf c)$ for at most
$r(n+1)$ steps.
If it does not finish within this time limit, stop the run,
double $t$, and return to Step~1.
Otherwise, let $D'=(T',\beta')$ be its output and compute
$\max_{a\in V(T')}\rho^*_{G,\mathbf c}(\beta'(a))$
by linear programming.
If this value exceeds $f(1)$, double $t$ and return to
Step~1. Otherwise, proceed to Step~3.

\item Define $\beta(a):=\beta'(a)\setminus\{v'\}$ for every
$a\in V(T')$, and return the tree decomposition
$D=(T',\beta)$ of $H$.
\end{enumerate}

We now analyze the reduction.
Let $w:=\operatorname{fhtw}(H)$.
Whenever $t\geq w$, Observation~\ref{obs:normalized-width-one}
gives $\operatorname{ifhtw}(G,\mathbf c)=1$.
Thus, $\mathcal A$ returns a decomposition whose maximum
weighted bag cost is at most $f(1)$ within $r(n+1)$ steps,
passing both checks.
Therefore, $\mathcal B$ terminates no later than the first
tested value of $t$ satisfying $t\geq w$.
Since $t$ starts at $2$ and doubles after each unsuccessful
iteration, the accepted value satisfies $t\leq2w$.

Since $w\leq n$, there are $\mathcal O(\log n)$ iterations.
The total time spent running $\mathcal A$ is at most
$\mathcal O(\log n)\,r(n+1)=n^{\mathcal O(1)}$,
because $r$ is a fixed polynomial.
The constructions and LP-based width checks also take
polynomial time in $\lVert H\rVert$.
Therefore, $\mathcal B$ runs in $\lVert H\rVert^{\mathcal O(1)}$ time.

Finally, by the covering argument above, the
fractional hypertree width of the returned decomposition
satisfies
\[
\max_{a\in V(T')}\rho_H^*(\beta(a))
\leq
t\max_{a\in V(T')}\rho^*_{G,\mathbf c}(\beta'(a))
\leq t f(1)
\leq 2f(1)w.
\]
Hence $\mathcal B$ is a polynomial-time constant-factor
approximation algorithm for ordinary fractional hypertree
width, contradicting its inapproximability under SSEH
and $P\neq NP$.

\section{Computing an Approximate Decomposition}
\label{sec:approximation}
The preceding section shows that, assuming SSEH and $P\neq NP$,
no algorithm can approximate IFHTW within a factor of $f(w')$ in
time $n^{g(w')}$ for any computable functions $f$ and $g$ when the
edge-cost ratio is unrestricted. We therefore consider approximation
guarantees that depend on the number of vertices.

In this section, we extend the separator-based framework of
Korchemna et al.~\cite{KorchemnaLSSX24} to normalized instance-weighted
fractional edge-cover costs. This yields a polynomial-time
$\mathcal{O}(\log^2 n)$-approximation for IFHTW.

\begin{theorem}
\label{thm:ifhtw-approximation}
Let $\mathcal{H}$ be a class of hypergraphs, each equipped with a
positive cost vector $\mathbf c$, such that $c_{\max}/c_{\min}$ is
unbounded over $\mathcal{H}$. There exists a polynomial-time
algorithm that, given $H\in\mathcal{H}$ with $n$ vertices, its cost
vector $\mathbf c$, and a positive real number $\omega'$, either
constructs a tree decomposition of $H$ with instance-weighted
fractional hypertree width at most $\mathcal{O}(\omega'\log^2 n)$
or correctly concludes that $\operatorname{ifhtw}(H,\mathbf c)>\omega'$.
The hidden constant is independent of $c_{\max}/c_{\min}$.
\end{theorem}

The framework of Korchemna et al.~\cite{KorchemnaLSSX24} constructs
a tree decomposition recursively using balanced separators. It first
solves a linear program for a fractional balanced separator. A
ball-growing argument then reduces the problem to rounding fractional
$(A,B)$-separators, incurring an $\mathcal{O}(\log\omega)$ loss,
where $\omega$ is the fractional hypertree width of the hypergraph.
Rounding a fractional $(A,B)$-separator incurs an additional
$\mathcal{O}(\log n)$ loss. The algorithm uses the resulting balanced
separator to divide the hypergraph into smaller components, constructs
their tree decompositions recursively, and combines them.

A difficulty arises in the instance-weighted setting because the
normalized edge costs $\bar c_e=c_e/c_{\max}$ can vary significantly.
In the unweighted analysis, the ball-growing argument relies on a
uniform lower bound on the fractional edge-cover value of the initial
ball~\cite[proof of Lemma~5.9]{KorchemnaLSSX24}. In the weighted
setting, the corresponding lower bound contains the factor
$\bar c_{\min}=c_{\min}/c_{\max}$
(Observation~\ref{obs:ball-cover-lower-bound}). Since this factor
can be arbitrarily close to zero, a direct application of the
ball-growing argument introduces a dependence on $c_{\max}/c_{\min}$
(Lemma~\ref{lem:weighted-cut-off}).

The rounding algorithm for fractional $(A,B)$-separators extends
directly to nonuniform edge costs (Theorem~\ref{t:2}). Its $\mathcal{O}(\log n)$ loss depends on
the fractional separator values $x(v)$ and edge-cover variables $y_e$,
rather than on the cost vector $\mathbf{c}$.
Thus, varying $\mathbf{c}$ changes the weighted objective value but
introduces no additional approximation loss.

To remove the dependence on $c_{\max}/c_{\min}$ from the ball-growing
step, we raise small edge costs to a threshold determined by the instance-weighted 
fractional edge-cover of $x$. The following lemma bounds the
increase in that cost.

\begin{lemma}
\label{lem:cost-flooring}
Let $H$ be a hypergraph with normalized edge costs $\bar c_e\in(0,1]$. Let $x:V(H)\to[0,1].$ Define a new normalized cost vector $\widehat{\mathbf c}$ by
$
\hat c_e:=
\max\left\{
\bar c_e,
\frac{\rho^*_{H,\mathbf c}(x)}{n}
\right\}
\ \text{for every }e\in E(H).
$
Then
$
\rho^*_{H,\mathbf c}(x)
\leq
\rho^*_{H,\widehat{\mathbf c}}(x)
\leq
2\rho^*_{H,\mathbf c}(x).
$
\end{lemma}

\begin{proof}
The value $\rho^*_{H,\mathbf c}(x)$ can be computed in polynomial time by solving the fractional edge-cover LP. Thus, the modified cost vector $\widehat{\mathbf c}$ can also be computed in polynomial time.

The LP admits an optimal solution $y$ with at most $n$ positive entries, each at most $1$. Hence $\sum_e y(e)\leq n$, and
\begin{align*}
\rho^*_{H,\widehat{\mathbf c}}(x)
&\leq \sum_{e\in E(H)}\hat c_e y(e)\\
&\leq \rho^*_{H,\mathbf c}(x)
+\frac{\rho^*_{H,\mathbf c}(x)}{n}
\sum_{e\in E(H)}y(e)\\
&\leq 2\rho^*_{H,\mathbf c}(x).
\end{align*}
\end{proof}

The choice of threshold controls the logarithmic term in the
ball-growing analysis. Let $W=\rho^*_{H,\mathbf c}(x)$ and
$\hat c_{\min}=\min_{e\in E(H)}\hat c_e$. By construction,
$\hat c_{\min}\geq W/n$, and Lemma~\ref{lem:cost-flooring} gives
$\rho^*_{H,\widehat{\mathbf c}}(x)\leq 2W\leq 2n\hat c_{\min}$.
Thus, for a fixed balance parameter, the logarithmic term in
Lemma~\ref{lem:weighted-cut-off} is $\mathcal{O}(\log n)$,
independently of $c_{\max}/c_{\min}$. Selecting a shell, the layer of vertices between two consecutive
balls, therefore incurs an $\mathcal{O}(\log n)$ loss in reducing
each cut-off step to rounding a fractional $(A,B)$-separator
(Lemma~\ref{lem:floored-cut-off}). Rounding this separator incurs
a second $\mathcal{O}(\log n)$ loss (Theorem~\ref{t:2}). The two
factors multiply, yielding the $\mathcal{O}(\log^2 n)$ guarantee
for balanced-separator rounding
(Theorem~\ref{thm:weighted-balanced-rounding}).

Theorem~\ref{thm:weighted-balanced-separator} also sharpens the balance
guarantee. Our algorithm returns a $(Z,2/3)$-balanced separator in
the instance-weighted setting, compared with the $(Z,5/6)$-balanced
separator guaranteed by Korchemna et al.~\cite[Theorem~5.5]{KorchemnaLSSX24}
in the unweighted setting.

Finally, in Section~\ref{sec:general-tree-decomposition}, we present
a general framework for constructing tree decompositions based on
the recursive balanced-separator method of Robertson and
Seymour~\cite{RS95} (see also Cygan et al.~\cite[Section~7.6.2]{CFK+15}).
The framework applies to any polynomial-time evaluable, monotone,
subadditive function $f:2^{V(G)}\to\mathbb{R}_{\geq 0}$ satisfying
$f(\emptyset)=0$. For $f(U)=\rho^*_{H,\mathbf c}(U)$,
Theorem~\ref{thm:weighted-balanced-separator} supplies the required
separator algorithm. Applying it at each recursive step yields the
polynomial-time $\mathcal{O}(\log^2 n)$-approximation for IFHTW
stated in Theorem~\ref{thm:ifhtw-approximation}. The remaining
proofs appear in Appendix~\ref{app:approximation}.

\mypara{Comparison with PANDAExpress.}
We now compare the evaluation bound obtained from our single tree
decomposition with that of PANDAExpress on families of bounded IFHTW.
Theorem~\ref{thm:ifhtw-approximation} bounds the width of the returned
decomposition in terms of an input threshold $w'$. To make the comparison,
we first express this bound in terms of the optimal $\operatorname{ifhtw}(H,\mathbf c)$.
Let
$
\sigma := \max_{v\in V(H)} \rho^*_{H,\mathbf c}(\{v\})
        = \max_{v\in V(H)} \min_{e\in E(H):\,v\in e} \bar c_e.
$
For families with IFHTW bounded by a fixed constant, we construct a
single tree decomposition by applying Theorem~\ref{thm:ifhtw-approximation}
with initial threshold $w' = \sigma$ and increasing the threshold by $\sigma$
after each unsuccessful call. Since every vertex occurs in some bag,
$\sigma \leq \operatorname{ifhtw}(H,\mathbf c)$. By subadditivity, the one-bag decomposition gives
$\operatorname{ifhtw}(H,\mathbf c) \leq n\sigma$. The algorithm therefore returns a decomposition
after at most $n$ calls. Each call takes
polynomial time, and the successful threshold is at most $2\operatorname{ifhtw}(H,\mathbf c)$. Thus, we construct in
polynomial time a decomposition of weighted width
$\mathcal{O}(\operatorname{ifhtw}(H,\mathbf c) \log^2 n)$.

Using this decomposition, Boolean conjunctive queries can be evaluated
in time proportional to $N^{\mathcal{O}(\operatorname{ifhtw}(H,\mathbf c)\log^2 n)}$, where $N := \max_{e\in E(H)} N_e$.
Under the same cardinality bounds,
PANDAExpress~\cite{AboKhamisNgoSuciu2026} uses data-dependent
partitioning and achieves the data-complexity bound
$N^{\operatorname{isubw}(H,\mathbf c)}$. Both terms omit input-reading
time and logarithmic factors. By Observation~\ref{obs:isubw-at-most-ifhtw},
$\operatorname{isubw}(H,\mathbf c) \leq \operatorname{ifhtw}(H,\mathbf c)$, so PANDAExpress can
achieve a smaller width-dependent exponent.

However, the data-complexity bound for PANDAExpress treats the query
as fixed and suppresses query-dependent factors. Our algorithm
guarantees polynomial planning time when the query size varies.
Thus, when both the query size and the database size vary, these bounds
do not imply a uniform end-to-end running-time advantage for either
approach.

\section{Summary}

We studied how relation cardinalities affect the selection of
a single fixed tree decomposition through instance-weighted
fractional hypertree width. We showed that FHTW and IFHTW
can favor different optimal decompositions, with unbounded
multiplicative losses when a decomposition optimized for one
measure is evaluated under the other. We also established
separations among the bounded-width classes defined by FHTW,
IFHTW, SUBW, and ISUBW. On the complexity side, we proved
that computing IFHTW exactly is NP-hard and, assuming SSEH
and $P\neq NP$, ruled out an $f(w')$-approximation running
in time $n^{g(w')}$ for any computable functions $f$ and $g$
depending only on the optimal IFHTW $w'$. Finally, we gave a polynomial-time
$\mathcal O(\log^2 n)$-approximation algorithm whose guarantee
is independent of $c_{\max}/c_{\min}$.

Two directions remain for further investigation.
First, what are the optimal tradeoffs between approximation
quality and running time for treewidth, FHTW, and IFHTW?
Current hardness results establish impossibility: they show
that certain approximation guarantees cannot be achieved,
but do not determine the best approximation ratios achievable
within a given running-time bound.
Closing the gaps between approximation algorithms and
inapproximability bounds therefore remains an important
direction. For IFHTW, can the $\mathcal O(\log^2 n)$
approximation factor be improved while retaining polynomial
running time, or can a matching hardness bound be established?

Second, the approximation
guarantees, obtained through linear programming, for FHTW and
IFHTW be improved? A natural direction is to develop stronger separator
relaxations and rounding methods that reduce the approximation
loss. For IFHTW, such an improvement should retain polynomial
running time and a guarantee independent of the ratio between
the largest and smallest edge costs.

\bibliographystyle{ACM-Reference-Format}
\bibliography{refs}

\appendix
\newpage
\appendix
\begin{center}
\large\bf Appendices
\end{center}

\section{Separations Between Bounded-Width Classes}
\label{app:separations}
In this section, we compare the bounded-width classes defined
by FHTW, IFHTW, SUBW, and ISUBW. A width measure is bounded
on a family if a single constant bounds its value on every
member. We first establish the inequalities underlying
the inclusions between these classes.

\begin{observation}
\label{obs:width-comparison}
For every hypergraph $H$ with a positive edge-cost vector
$\mathbf c$, we have
$$
\frac{c_{\min}}{c_{\max}}\operatorname{fhtw}(H)
\leq
\operatorname{ifhtw}(H,\mathbf c)
\leq
\operatorname{fhtw}(H).
$$
\end{observation}

\begin{proof}
Since $c_{\min}/c_{\max}\leq \bar c_e\leq 1$ for every edge $e$,
minimizing over fractional edge covers of any set $B\subseteq V(H)$ gives
$$
\frac{c_{\min}}{c_{\max}}\rho_H^*(B)
\leq \rho^*_{H,\mathbf c}(B)
\leq \rho_H^*(B).
$$

For the upper bound, let $D_1$ be an FHTW-optimal tree decomposition
of $H$. Applying the upper bound to every bag of $D_1$, we obtain
$$
\operatorname{ifhtw}(H,\mathbf c)
\leq \operatorname{width}_{\rho^*_{H,\mathbf c}}(D_1)
\leq \operatorname{width}_{\rho_H^*}(D_1)
= \operatorname{fhtw}(H).
$$

For the lower bound, let $D_2$ be an IFHTW-optimal tree decomposition
of $(H,\mathbf c)$. Applying the lower bound to every bag of $D_2$,
we obtain
$$
\frac{c_{\min}}{c_{\max}}\operatorname{fhtw}(H)
\leq \frac{c_{\min}}{c_{\max}}\operatorname{width}_{\rho_H^*}(D_2)
\leq \operatorname{width}_{\rho^*_{H,\mathbf c}}(D_2)
= \operatorname{ifhtw}(H,\mathbf c).
$$
\end{proof}

Thus, bounded FHTW implies bounded IFHTW, and the converse
holds whenever the cost ratio $c_{\max}/c_{\min}$ is
uniformly bounded across the family. A separation between
these two bounded-width classes therefore requires an
unbounded cost ratio.

We next show that bounded IFHTW implies bounded ISUBW.

\begin{observation}
\label{obs:isubw-at-most-ifhtw}
For every $b_c\in\mathcal S(H,\mathbf c)$ and
$S\subseteq V(H)$, we have
$b_c(S)\leq\rho^*_{H,\mathbf c}(S)$.
Consequently,
$\operatorname{isubw}(H,\mathbf c)
\leq\operatorname{ifhtw}(H,\mathbf c)$.
\end{observation}

\begin{proof}
We adapt the argument underlying Shearer's
lemma~\cite{ChungGrahamFranklShearer1986}
to normalized weighted edge-cover costs.
Fix $b_c\in\mathcal S(H,\mathbf c)$ and $S\subseteq V(H)$,
and let $\gamma$ attain $\rho^*_{H,\mathbf c}(S)$.
Order $S=\{v_1,\ldots,v_m\}$, set
$S_i:=\{v_1,\ldots,v_i\}$ and $S_0:=\emptyset$, and write
$\Delta_i:=b_c(S_i)-b_c(S_{i-1})\geq0$.
By monotonicity, telescoping, and submodularity,
$b_c(e)\geq b_c(e\cap S)\geq\sum_{i:v_i\in e}\Delta_i$.
Using $b_c(e)\leq\bar c_e$ and the covering constraints,
we obtain
$$
\begin{aligned}
\rho^*_{H,\mathbf c}(S)
&=\sum_{e\in E(H)}\bar c_e\gamma(e)
\geq\sum_{e\in E(H)}\gamma(e)b_c(e)\\
&\geq\sum_{i=1}^{m}\Delta_i
       \sum_{\substack{e\in E(H)\\v_i\in e}}\gamma(e)
\geq\sum_{i=1}^{m}\Delta_i
=b_c(S).
\end{aligned}
$$
Now let $(T,\beta)$ attain $\operatorname{ifhtw}(H,\mathbf c)$.
The preceding inequality gives
$\operatorname{width}_{b_c}(H)
\leq\max_{t\in V(T)}b_c(\beta(t))
\leq\operatorname{ifhtw}(H,\mathbf c)$
for every $b_c\in\mathcal S(H,\mathbf c)$.
Taking the supremum over $b_c$ proves the claimed
comparison between ISUBW and IFHTW.
\end{proof}

Taking $\mathbf c=\mathbf1$ in
Observation~\ref{obs:isubw-at-most-ifhtw} recovers
$\operatorname{subw}(H)\leq\operatorname{fhtw}(H)$.
Moreover, $\operatorname{isubw}(H,\mathbf c)
\leq\operatorname{subw}(H)$ follows immediately from
$\mathcal S(H,\mathbf c)\subseteq\mathcal S(H)$,
since $\bar c_e\leq1$ for every edge.

We now establish the separations among the bounded-width
classes depicted in Figure~\ref{fig:bounded-width-classes-2}.
Each separation is witnessed by a family in which one
width measure remains bounded while another grows
arbitrarily large.

\begin{observation}
\label{obs:bounded-ifhtw-unbounded-subw}
There exists a family of weighted hypergraphs with bounded
IFHTW and unbounded submodular width.
\end{observation}

\begin{proof}
Fix a constant $C\geq1$.
For every sufficiently large $n$, let $H_n$ be the clique
on $n$ vertices and choose an edge cover $F_n$ containing
$\lceil n/2\rceil$ edges.
Assign costs
$$
c_e=
\begin{cases}
C, & e\in F_n,\\
n, & e\notin F_n.
\end{cases}
$$

The function $b(X):=|X|/2$ is normalized, monotone, and
submodular, and satisfies $b(e)=1$ for every edge of $H_n$.
Every tree decomposition of $H_n$ contains a bag containing
all $n$ vertices. Hence,
$\operatorname{subw}(H_n)\geq b(V(H_n))=n/2$.

On the other hand, since $F_n$ covers all vertices and
$c_{\max}=n$, the decomposition consisting of one bag
$V(H_n)$ gives
$\operatorname{ifhtw}(H_n,\mathbf c)
\leq C\lceil n/2\rceil/n < C$.
Thus, IFHTW remains bounded while submodular width grows
arbitrarily large.
\end{proof}

\begin{observation}
\label{obs:bounded-subw-unbounded-ifhtw}
There exists a family of weighted hypergraphs with bounded
submodular width and unbounded IFHTW.
\end{observation}

\begin{proof}
Let $\mathcal H$ be the family of hypergraphs with bounded
submodular width and unbounded FHTW constructed by
Marx~\cite{Marx2013TractableHypergraph}.
Fix a constant $C\geq1$ and assign $c_e:=C$ to every edge
of every $H\in\mathcal H$.
Then $\bar c_e=1$ for every edge, so
$$
\operatorname{ifhtw}(H,\mathbf c)
=
\operatorname{fhtw}(H).
$$
Thus, this family has bounded submodular width and
unbounded IFHTW.
\end{proof}

\begin{observation}
\label{obs:bounded-ifhtw-subw-unbounded-fhtw}
There exists a family of weighted hypergraphs with bounded
IFHTW and bounded submodular width, but unbounded FHTW.
\end{observation}

\begin{proof}
We use Marx's construction~\cite{Marx2009TruthTables},
which we restate for the reader's convenience.
Fix an integer $z\geq5$.
For every $d\geq1$, the hypergraph $H(d,z)$ has vertex set
$$
V(H(d,z))
=
\{v_{i,j}:0\leq i\leq d,\ 0\leq j<2^i\}.
$$
The vertices are arranged in $d+1$ levels, with level $i$
consisting of $v_{i,0},\ldots,v_{i,2^i-1}$, ordered from
left to right.
There are two types of hyperedges:
\begin{itemize}
    \item For every $0\leq k<2^d$, a large hyperedge
    $$
    E_k
    :=
    \left\{
    v_{i,\lfloor k/2^{d-i}\rfloor}:0\leq i\leq d
    \right\},
    $$
    consisting of a root-to-leaf path.
    \item For every level $i$, a small hyperedge
    $\{v_{i,j_1},v_{i,j_2}\}$ whenever
    $0\leq j_1<j_2<2^i$ and $j_2-j_1\leq z$.
\end{itemize}
Assign costs
$$
c_e=
\begin{cases}
1, & e\text{ is large},\\
2^d, & e\text{ is small}.
\end{cases}
$$
Thus, $c_{\max}=2^d$.

We construct a decomposition $D=(T,\beta)$.
Let $T$ be the path with nodes $0,\ldots,2^d-1$
in this order. For each node $k$, write
$j_i(k):=\lfloor k/2^{d-i}\rfloor$ and define
$$
\beta(k)
:=
\bigcup_{i=0}^{d}
\left\{
v_{i,j}:
j_i(k)\leq j\leq
\min\{j_i(k)+z,2^i-1\}
\right\}.
$$
Thus, each bag contains the large hyperedge $E_k$ and
at most $z$ additional vertices to its right on each level.

Every large hyperedge $E_k$ is contained in $\beta(k)$.
Every small hyperedge $\{v_{i,j_1},v_{i,j_2}\}$ with
$j_1<j_2$ is contained in $\beta(j_1 2^{d-i})$.
Moreover, a vertex $v_{i,j}$ belongs precisely to the bags
whose indices satisfy
$$
\max\{0,j-z\}2^{d-i}
\leq k
\leq
(j+1)2^{d-i}-1.
$$
These indices are consecutive, so $D$ is a valid tree
decomposition.

The $2^d$ large hyperedges cover all vertices, and each
has normalized cost $2^{-d}$.
Consequently, every bag satisfies
$$
\rho^*_{H(d,z),\mathbf c}(\beta(k))
\leq
\sum_{\ell=0}^{2^d-1}\bar c_{E_\ell}
=
2^d\cdot2^{-d}
=
1.
$$
Hence $\operatorname{ifhtw}(H(d,z),\mathbf c)\leq1$.

As recalled above, for fixed $z\geq5$, the family $H(d,z)$
has bounded submodular width and unbounded FHTW.
Together with the IFHTW bound above, this proves the observation.
\end{proof}

\begin{observation}
\label{obs:bounded-isubw-unbounded-subw-ifhtw}
There exists a family of weighted hypergraphs with bounded
instance-weighted submodular width, but unbounded submodular
width and unbounded IFHTW.
\end{observation}

\begin{proof}
Fix an integer $z\geq5$ and a constant $C\geq1$.
For every sufficiently large $d$, let $K_d$ be the clique
on $2^d$ vertices from
Observation~\ref{obs:bounded-ifhtw-unbounded-subw},
and let $H(d,z)$ be a vertex-disjoint copy of Marx's hypergraph
used in Observation~\ref{obs:bounded-ifhtw-subw-unbounded-fhtw}.

Choose a vertex $u\in V(K_d)$ and add the bridge hyperedge
$e_0:=\{u,v_{0,0}\}$.
The resulting hypergraph $G_d$ has
$$
V(G_d)=V(K_d)\,\dot\cup\,V(H(d,z))
$$
and
$$
E(G_d)=E(K_d)\cup E(H(d,z))\cup\{e_0\}.
$$
Assign costs
$$
c_e=
\begin{cases}
C, & e\in E(K_d),\\
2^{d-1}, & e\in E(H(d,z)),\\
2^d, & e=e_0.
\end{cases}
$$
Thus, $c_{\max}=2^d$.
The clique edges, the edges of Marx's component, and the
bridge have normalized costs $C/2^d$, $1/2$, and $1$,
respectively.

We first show that ISUBW is bounded.
Fix any $b_c\in\mathcal S(G_d,\mathbf c)$.
Since $H(d,z)$ has bounded submodular width and
$b_c(e)\leq1/2\leq1$ on its edges, it admits a tree
decomposition of $b_c$-width at most a constant $M$
independent of $d$.
Attach the bridge bag to a bag containing $v_{0,0}$,
and attach the clique bag to the bridge bag.

Under the normalized costs of $G_d$, the clique bag has
cover cost at most $C/2$, so $b_c(V(K_d))\leq C/2$.
The bridge bag satisfies $b_c(e_0)\leq1$, and all remaining
bags have $b_c$-value at most $M$.
Since this construction applies to every $b_c$,
$$
\operatorname{isubw}(G_d,\mathbf c)
\leq\max\{C/2,1,M\}
=O(1).
$$

To show that SUBW is unbounded, define
$b(X):=|X\cap V(K_d)|/2$.
This function is normalized, monotone, submodular, and
edge-dominated on $G_d$.
Every tree decomposition of $G_d$ contains a bag containing
all $2^d$ clique vertices, whose $b$-value is $2^{d-1}$.
Therefore,
$$
\operatorname{subw}(G_d)
\geq\operatorname{width}_b(G_d)
\geq2^{d-1}
\longrightarrow\infty.
$$

Finally, let $H'$ be obtained from $H(d,z)$ by adding the
singleton hyperedge $\{v_{0,0}\}$.
Retain cost $2^{d-1}$ on every original edge and assign
cost $2^d$ to the singleton.
The singleton has normalized cost $1$, whereas every
original edge has normalized cost $1/2$.
Since every large hyperedge also contains $v_{0,0}$,
the singleton can be omitted from an optimal fractional
cover. Moreover, adding a singleton does not change the
valid tree decompositions. Hence,
$$
\operatorname{ifhtw}(H',\mathbf c)
=
\frac12\operatorname{fhtw}(H(d,z))
\longrightarrow\infty.
$$

Now let $(T,\beta)$ attain $\operatorname{ifhtw}(G_d,\mathbf c)$.
Set $T':=T$ and delete the clique vertices from every bag,
defining $\beta'(t)=\beta(t)\setminus V(K_d)$.
Under this restriction, the clique edges disappear and
the bridge becomes the singleton $\{v_{0,0}\}$.
Thus, $(T',\beta')$ is a tree decomposition of $H'$.
$$
\begin{aligned}
\operatorname{ifhtw}(G_d,\mathbf c)
&=\max_{t\in V(T)}
  \rho^*_{G_d,\mathbf c}(\beta(t))
\geq
\max_{t\in V(T')}
  \rho^*_{G_d,\mathbf c}(\beta'(t))\\
&\geq
\operatorname{ifhtw}(H',\mathbf c)
\longrightarrow\infty.
\end{aligned}
$$

\end{proof}

\section{Computing an Approximate Decomposition}
\label{app:approximation}

\subsection{Computing an $A$--$B$ Separator by Rounding}
We show how to obtain an $(A,B)$-separator in $H$ by rounding a fractional solution, as formalized in the theorem below. 
\begin{theorem}
\label{t:2}
Given a hypergraph $H$, two sets $A,B \subseteq V(H)$, and a fractional
$(A,B)$-separator $x \colon V(H) \to [0,1]$ with
$\operatorname{supp}(x)=R$, one can compute in
$\lVert H\rVert^{O(1)}$ time an $(A,B)$-separator $S \subseteq R$
satisfying
\[
\rho^{*}_{H,\mathbf c}(S)
\leq
\mathcal{O}(\log n)
\cdot \rho^{*}_{H,\mathbf c}(x).
\]
\end{theorem}

The $\mathcal{O}(\log n)$ separator-rounding factor in our IFHTW framework is asymptotically tight. Korchemna et al.~\cite[Section~7.3]{KorchemnaLSSX24} construct a family of hypergraphs admitting fractional $(A,B)$-separators with constant fractional edge-cover cost, while every integral $(A,B)$-separator contained in $\operatorname{supp}(x)$ has fractional edge-cover cost $\Omega(\log n)$. Ordinary FHTW is the equal-cost special case of IFHTW. Therefore, their construction also establishes a matching lower bound for our instance-weighted rounding guarantee.

Korchemna et al.~\cite{KorchemnaLSSX24} refine the $\mathcal{O}(\log n)$ rounding factor using $\alpha_H(R)$ and $\mu_H$. By Corollary~3.7 of Korchemna et al, a relevant separator $S$ with $\rho_H^*(S)\leq\omega$ is contained in a region $R$ formed by at most $\omega$ bags of the current decomposition. If this decomposition has fractional hypertree width $\widehat{\omega}$, then $\alpha_H(R)\leq\rho_H^*(R)\leq\omega\widehat{\omega}$. Thus, improving the current decomposition decreases this upper bound on $\alpha_H(R)$ as $\widehat{\omega}$ decrease. Moreover, Lemma~6.3 of their paper establishes $\mu_H\leq 2\eta_H\omega$, where $\omega=\operatorname{fhtw}(H)$, providing an alternative $\mathcal{O}(\omega)$ rounding factor when $\eta_H$ is bounded. However, these deductions rely on the unweighted fractional edge-cover objective. Although both results remain valid for the underlying hypergraph, replacing their unweighted quantities with the corresponding normalized instance-weighted quantities is not generally valid when $c_{\max}/c_{\min}$ is unbounded. Consequently, these arguments do not directly replace the $\mathcal{O}(\log n)$ factor with a bound depending only on IFHTW. Structural improvements based directly on $\alpha_H(R)$ or $\mu_H$ remain possible, yielding the stronger guarantee $\rho^*_{H,\mathbf c}(S)\leq \min\{8+4\ln\alpha_H(R),6\mu_H\}\cdot\rho^*_{H,\mathbf c}(x)$. Nevertheless, the weaker $\mathcal{O}(\log n)$ rounding guarantee is sufficient for our purposes.

We follow the rounding construction of Korchemna et al.~\cite[Section~4.1]{KorchemnaLSSX24}. Let $R:=\operatorname{supp}(x)$. Construct an auxiliary hypergraph $H'$ by setting $V(H'):=V(H)\cup\{a,b\}$ and $E(H'):=E(H)\cup\{\{a,u\}:u\in A\}\cup\{\{b,v\}:v\in B\}$, where $a$ and $b$ are two dummy vertices. The newly added hyperedges are used only to define distances and are not included in the weighted edge-cover objective. Extend $x$ to $V(H')$ by setting $x(a):=x(b):=0$.

For every $v\in V(H')$, define $d_v:=\operatorname{dist}^{*}_{H',x}(a,v)$ and $I_v:=[d_v-x(v),d_v]$. For every $r\in[0,1]$, define $S_r:=\{v\in V(H'):x(v)>0\text{ and }r\in I_v\}$. Korchemna et al.~\cite[Observations~4.3 and~4.4]{KorchemnaLSSX24} show that $\bigcap_{v\in e}I_v\neq\varnothing$ for every $e\in E(H')$, and that $S_r\subseteq R$ is an $(A,B)$-separator in $H$ for every $r\in[0,1]$.

To select the threshold, collect all endpoints of the intervals $I_v$ that lie in $[0,1]$ and one representative point between every two consecutive endpoints. Let $\mathcal{R}$ be the resulting polynomial-size set of candidate thresholds. Since $S_r$ remains unchanged between consecutive endpoints, every distinct separator produced by the construction is represented in $\mathcal{R}$. We choose $r^*\in\operatorname*{arg\,min}_{r\in\mathcal{R}}\rho^{*}_{H,\mathbf{c}}(S_r)$ and return $S:=S_{r^*}$. The value of every candidate can be computed by linear programming, so the algorithm runs in polynomial time.

\paragraph{Analysis.}
The following lemma shows that, at the cost of increasing $\rho^*_{H,\mathbf c}(x)$ by at most a factor of two, we may assume that no vertex $v$ satisfies $0<x(v)<1/n$.

\begin{lemma}
Let $H$ be a hypergraph with a positive hyperedge-cost vector $\mathbf c$. Assuming $c_{\max}:=\max_{e\in E(H)}c_e>0$, define the normalized cost $\bar c_e:=c_e/c_{\max}$ for each $e\in E(H)$, and let $x:V(H)\to[0,1]$ be a fractional $(A,B)$-separator with $\operatorname{supp}(x)=R$. One can compute in polynomial time a fractional $(A,B)$-separator $\widetilde{x}:V(H)\to[0,1]$ with $\operatorname{supp}(\widetilde{x})\subseteq R$ such that $\widetilde{x}(v)\in\{0\}\cup[1/n,1]$ for every $v\in V(H)$ and $\rho^*_{H,\mathbf c}(\widetilde{x})\leq 2\rho^*_{H,\mathbf c}(x)$.
\end{lemma}

\begin{proof}
Define $\widetilde{x}(v)=0$ if $x(v)\leq 1/(2n)$, and $\widetilde{x}(v)=\min\{2x(v),1\}$ otherwise. Clearly, $\operatorname{supp}(\widetilde{x})\subseteq R$ and $\widetilde{x}(v)\in\{0\}\cup[1/n,1]$ for every vertex $v$.

To verify that $\widetilde{x}$ is a fractional $(A,B)$-separator, consider any simple $A$--$B$ path $P$ and let $V_{\mathrm{small}}=\{v\in V(P):x(v)\leq 1/(2n)\}$. If $\widetilde{x}(v)=1$ for some $v\in V(P)$, the claim is immediate. Otherwise, $\sum_{v\in V(P)}\widetilde{x}(v)=2(\sum_{v\in V(P)}x(v)-\sum_{v\in V_{\mathrm{small}}}x(v))\geq 2(1-n/(2n))=1$.

Finally, let $y$ be an optimal fractional edge cover of $x$ under the cost vector $\mathbf c$. Define $\widetilde{y}_e=\min\{2y_e,1\}$ for every $e\in E(H)$. Then $\widetilde{y}$ is a fractional edge cover of $\widetilde{x}$, and nonnegativity of the costs gives $\rho^*_{H,\mathbf c}(\widetilde{x})\leq\sum_{e\in E(H)} \bar c_e\widetilde{y}_e\leq 2\sum_{e\in E(H)}\bar c_e y_e=2\rho^*_{H,\mathbf c}(x)$.
\end{proof}

Next, we show that $\rho^{*}_{H,\mathbf c}(S_{r^*})
\leq
\mathcal{O}(\log n)
\cdot \rho^{*}_{H,\mathbf c}(x)$. Let $\widetilde{x}$ be the fractional $(A,B)$-separator obtained from the preceding lemma. let $\widetilde{y}:E\to[0,1]$ be a minimum-cost fractional edge cover of $\widetilde{x}$ under the cost vector $\mathbf c$. $d_v$, $I_v$, $S_r$, and $r^*$ are defined using $\widetilde{x}$. For each $r\in[0,1]$, we construct a canonical fractional edge cover $\widetilde{y}_r$ of $S_r$. For every $e\in E$, define $m_r(e)=\max\{1/\widetilde{x}(v):v\in S_r\cap e\}$, with $m_r(e)=0$ when $S_r\cap e=\emptyset$, and set $\widetilde{y}_r(e)=\min\{m_r(e)\widetilde{y}(e),1\}$. It is straightforward to verify that $\widetilde{y}_r$ is a fractional edge cover of $S_r$. Indeed, fix any $v\in S_r$. If $\widetilde{y}_r(e)=1$ for some edge $e\ni v$, then $v$ is covered. Otherwise, $\widetilde{y}_r(e)=m_r(e)\widetilde{y}(e)\geq \widetilde{y}(e)/\widetilde{x}(v)$ for every $e\ni v$, and hence $\sum_{e\in E:v\in e}\widetilde{y}_r(e)\geq \frac{1}{\widetilde{x}(v)}\sum_{e\in E:v\in e}\widetilde{y}(e)\geq 1$, since $\widetilde{y}$ fractionally covers $\widetilde{x}$.

Let $r$ be sampled uniformly from $[0,1]$. By the choice of $r^*$ and  $\widetilde{y}_r$, we have \[\rho^*_{H,\mathbf c}(S_{r^*})\leq \mathbb{E}[\rho^*_{H,\mathbf c}(S_r)]\leq \mathbb{E}[\sum_{e\in E} \bar c_e \widetilde{y}_r(e)]\leq \mathbb{E}[\sum_{e\in E}\bar c_e m_r(e)\widetilde{y}(e)]=\sum_{e\in E}\bar c_e \widetilde{y}(e)\mathbb{E}[m_r(e)]\].

Next, we need to bound $\mathbb{E}[m_r(e)]$ for each $e$ in Hypergraph. Fix $e\in E$ and choose $q\in\bigcap_{v\in e}I_v$, which exists by Observation~4.3 of Korchemna et al.~\cite{KorchemnaLSSX24}. By Observation~4.6 of the same paper, $m_r(e)\geq t$ implies $r\in[q-1/t,q+1/t]$ for every $t>0$. Indeed, if $m_r(e)\geq t$, there exists $v\in S_r\cap e$ with $\widetilde{x}(v)\leq 1/t$. Both $r$ and $q$ belong to $I_v$, whose length is at most $1/t$, so $|r-q|\leq 1/t$. Taking $t=2^i$, we obtain $\Pr[m_r(e)\geq 2^i]\leq 2^{1-i}$ for every integer $i\geq 0$. Consequently, $\Pr[2^i\leq m_r(e)<2^{i+1}]\leq \Pr[m_r(e)\geq 2^i]\leq 2^{1-i}$. We can now conclude the analysis
as follows.

\begin{align*}
\mathbb{E}_r[m_r(e)]
&\leq \sum_{i=0}^{\lfloor\log_2 n\rfloor}
2^{i+1}\Pr[2^i\leq m_r(e)<2^{i+1}] \\
&\leq \sum_{i=0}^{\lfloor\log_2 n\rfloor}
2^{i+1}\cdot 2^{1-i} \\
&=4(\lfloor\log_2 n\rfloor+1)
=\mathcal{O}(\log n).
\end{align*}

Substituting this bound and using the optimality of $\widetilde{y}$, we obtain $\rho^*_{H,\mathbf c}(S_{r^*})\leq \mathcal{O}(\log n)\sum_{e\in E}\bar c_e \widetilde{y}(e)=\mathcal{O}(\log n)\rho^*_{H,\mathbf c}(x)$, completing the proof.

\subsection{Computing balanced separators}
In this section, we build on the $(A,B)$-separator algorithm from the previous section to develop a polynomial-time algorithm for finding balanced separators with small weighted fractional edge-cover cost. Given a set $Z\subseteq V(H)$, the separator ensures that the part of $Z$ in each remaining connected component has weighted fractional edge-cover cost at most a fixed fraction of that of $Z$. Write $\bar c_e:=c_e/c_{\max}$, where $c_{\max}=\max_{e\in E(H)}c_e>0$. 

We adapt Definitions~5.1 and~5.2 of Korchemna et al. to these normalized costs.

\begin{definition}[$(Z,\varphi)$-balanced separator]
Let $H$ be a hypergraph with nonnegative edge costs $\mathbf c$, let $Z\subseteq V(H)$, and let $\varphi\in(0,1)$. A set $S\subseteq V(H)$ is a $(Z,\varphi)$-balanced separator if $\rho^*_{H,\mathbf c}(C\cap Z)\leq\varphi\rho^*_{H,\mathbf c}(Z)$ for every connected component $C$ of $H-S$.
\end{definition}

The first definition measures the part of $Z$ in each remaining component by its minimum weighted fractional edge-cover cost. To obtain a formulation suitable for defining fractional balanced separators, we instead consider a fixed assignment of edge mass.

\begin{definition}[$(\gamma,\varphi)$-balanced separator]
Let $H$ be a hypergraph with normalized edge costs $\bar c_e$,, let $\gamma:E(H)\to[0,1]$, and let $\varphi\in(0,1)$. A set $S\subseteq V(H)$ is a $(\gamma,\varphi)$-balanced separator if $\sum_{e\in E(H):e\cap C\neq\emptyset}\bar c_e\gamma(e)\leq\varphi\sum_{e\in E(H)}\bar c_e\gamma(e)$ for every connected component $C$ of $H-S$.
\end{definition}

The second formulation uses the fixed edge masses $\bar c_e\gamma(e)$ and naturally extends to fractional balanced separators through fractional distances. Moreover, it implies the first condition when $\gamma$ is a minimum-cost fractional edge cover of $Z$. Indeed, for every connected component $C$ of $H-S$, we have $\rho^*_{H,\mathbf c}(C\cap Z)\leq\sum_{e:e\cap C\neq\emptyset}\bar c_e\gamma(e)\leq\varphi\sum_{e\in E(H)}\bar c_e\gamma(e)=\varphi\rho^*_{H,\mathbf c}(Z)$. Thus, every $(\gamma,\varphi)$-balanced separator is also a $(Z,\varphi)$-balanced separator, and the minimum separator cost under the first definition is at most that under the second.

To motivate the definition, fix a function $x:V(H)\to[0,1]$ and a hyperedge $e$. Let $C_e=\{v\in V(H):\mathsf{dist}_{H,x}(e,v)\leq1\}$ be the region reachable from $e$ within weighted distance $1$. Suppose this region is balanced, meaning that $\sum_{e':e'\cap C_e\neq\emptyset}\bar c_{e'}\gamma(e')\leq\varphi\sum_{e'\in E(H)}\bar c_{e'}\gamma(e')$. The edges outside this region therefore carry at least a $(1-\varphi)$-fraction of the total mass. For every such edge $e'$, we have $\mathsf{dist}^*_{H,x}(e,e')=1$, where $\mathsf{dist}^*_{H,x}=\min\{\mathsf{dist}_{H,x},1\}$. Since all contributions are nonnegative, $\sum_{e'\in E(H)}\mathsf{dist}^*_{H,x}(e,e')\bar c_{e'}\gamma(e')\geq\sum_{e':e'\cap C_e=\emptyset}\bar c_{e'}\gamma(e')\geq(1-\varphi)\sum_{e'\in E(H)}\bar c_{e'}\gamma(e')$. We use this final inequality, imposed for every hyperedge $e$, to define fractional balance.

\begin{definition}[Fractional $(\gamma,\varphi)$-balanced separator]
Let $H$ be a hypergraph with normalized edge costs $\bar c_e$, let $\gamma:E(H)\to[0,1]$, and let $\varphi\in(0,1)$. A function $x:V(H)\to[0,1]$ is a fractional $(\gamma,\varphi)$-balanced separator if
\[
\sum_{e'\in E(H)}
\mathsf{dist}^*_{H,x}(e,e')\,\bar c_{e'}\gamma(e')
\geq
(1-\varphi)\sum_{e'\in E(H)}\bar c_{e'}\gamma(e').
\]
for every $e\in E(H)$.
\end{definition}

An integral $(\gamma,\varphi)$-balanced separator naturally induces a fractional $(\gamma,\varphi)$-balanced separator through its indicator function. For $S\subseteq V(H)$, define $I_S:V(H)\to[0,1]$ by $I_S(v)=1$ when $v\in S$ and $I_S(v)=0$ otherwise.

\begin{observation}
 $S$ is a $(\gamma,\varphi)$-balanced separator if and only if $I_S$ is a fractional $(\gamma,\varphi)$-balanced separator.
\end{observation}

\begin{proof}
By rearranging the definition, a function $x$ is a fractional $(\gamma,\varphi)$-balanced separator if and only if $\sum_{e'\in E(H)}(1-\mathsf{dist}^*_{H,x}(e,e'))\bar c_{e'}\gamma(e')\leq\varphi\sum_{e'\in E(H)}\bar c_{e'}\gamma(e')$ for every $e\in E(H)$.

Now set $x=I_S$. For any hyperedge $e\not\subseteq S$, let $C$ be the unique connected component of $H-S$ intersecting $e$. We have $\mathsf{dist}^*_{H,I_S}(e,e')=0$ when $e'\cap C\neq\emptyset$, and $\mathsf{dist}^*_{H,I_S}(e,e')=1$ otherwise. Hence, $\sum_{e'\in E(H)}(1-\mathsf{dist}^*_{H,I_S}(e,e'))\bar c_{e'}\gamma(e')=\sum_{e':e'\cap C\neq\emptyset}\bar c_{e'}\gamma(e')$. The rewritten fractional balance condition for $e$ is therefore exactly the integral balance condition for $C$.

If $e\subseteq S$, all its distances are $1$, so its fractional balance condition holds automatically. Thus, the two conditions are equivalent.
\end{proof}

We can now state the main result of this section.

\begin{theorem}
\label{thm:weighted-balanced-separator}
Let $H$ be a hypergraph with normalized positive edge costs $\bar c_e$, a set $Z\subseteq V(H)$ with a fractional edge cover $\gamma:E(H)\to[0,1]$ satisfying $\sum_{e\in E(H)}\bar c_e\gamma(e)=\rho^*_{H,\mathbf c}(Z)$, and a set $R\subseteq V(H)$ that is a $(\gamma,\frac12)$-balanced separator, one can compute in time $H^{\mathcal{O}(1)}$ a $(Z,\frac23)$-balanced separator $S\subseteq R$ satisfying
\[
\rho^*_{H,\mathbf c}(S)
\leq
\mathcal{O}(\log^2 n)\,
\rho^*_{H,\mathbf c}(S')
\]
for every $(\gamma,\frac12)$-balanced separator $S'\subseteq R$. 
\end{theorem}

\subsubsection{Linear program for balanced separator}

In this subsection, we show that a minimum-cost fractional balanced separator under the normalized edge costs $\bar c_e$ can be computed by solving a linear program.

\begin{lemma}
\label{lem:optimal-fractional-balanced-separator}
Given a hypergraph $H$ with normalized positive edge costs $\bar c_e$, a function $\gamma:E(H)\to[0,1]$, a rational number $\varphi\in(0,1)$, and a set $R\subseteq V(H)$ that is a $(\gamma,\varphi)$-balanced separator, one can compute in time $H^{\mathcal{O}(1)}$ a fractional $(\gamma,\varphi)$-balanced separator $x:V(H)\to[0,1]$ with $\operatorname{supp}(x)\subseteq R$ that minimizes $\rho^*_{H,\mathbf c}(x)$ among all such fractional separators.
\end{lemma}

The variables of our LP are defined as follows. We first introduce a variable $x_v\in[0,1]$ for each vertex $v\in V(H)$ and a variable $y_e\in[0,1]$ for each hyperedge $e\in E(H)$. The variables $x_v$ describe the fractional separator, while the variables $y_e$ describe its fractional edge cover. Our objective is to minimize $\sum_{e\in E(H)}\bar c_e y_e$.

We impose $x_v=0$ for every $v\notin R$ to restrict the separator to $R$, and $\sum_{e\in E(H):v\in e}y_e\geq x_v$ for every vertex $v$ to ensure that $y$ fractionally covers $x$. We also require $x$ to satisfy the fractional balance condition.

However, the fractional balance condition involves $\mathsf{dist}^*_{H,x}(e,e')$, which is the minimum vertex distance over all pairs $v\in e$ and $v'\in e'$. For distinct vertices $v$ and $v''$, the vertex distance satisfies $\mathsf{dist}_{H,x}(v,v'')=\min_{v'\text{ adjacent to }v''}\{\mathsf{dist}_{H,x}(v,v')+x_{v''}\}$. Since these minima are not linear expressions, we introduce auxiliary variables $d_{v,v'}\in[0,1]$ and impose $d_{v,v}=x_v$ and $d_{v,v''}\leq d_{v,v'}+x_{v''}$ whenever $v''$ is adjacent to $v'$. Similarly, we introduce $d_{e,e'}\in[0,1]$ and impose $d_{e,e'}\leq d_{v,v'}$ for every $v\in e$ and $v'\in e'$. We will show below that these linear constraints, together with the balance constraints, still guarantee that $x$ is a fractional $(\gamma,\varphi)$-balanced separator.

Let $G$ be the primal graph of $H$. The resulting LP is
\[
\begin{aligned}
\min\quad
& \sum_{e\in E(H)}\bar c_e y_e \\
\text{s.t.}\quad
& \text{all variables belong to }[0,1],\\
& x_v=0
&& \forall v\in V(H)\setminus R,\\
& \sum_{e\in E(H):v\in e}y_e\geq x_v
&& \forall v\in V(H),\\
& \sum_{e'\in E(H)}d_{e,e'}\bar c_{e'}\gamma(e')
  \geq(1-\varphi)\sum_{e'\in E(H)}\bar c_{e'}\gamma(e')
&& \forall e\in E(H),\\
& d_{v,v}=x_v
&& \forall v\in V(H),\\
& d_{v,v''}\leq d_{v,v'}+x_{v''}
&& \forall v,v',v''\in V(H):\{v',v''\}\in E(G),\\
& d_{e,e'}\leq d_{v,v'}
&& \forall e,e'\in E(H),\ v\in e,\ v'\in e'.
\end{aligned}
\]

\begin{observation}
\label{obs:lp-distance-bounds}
Let $\{\hat{x}_v,\hat{y}_e,\hat{d}_{v,v'},\hat{d}_{e,e'}\}$ be a feasible solution of the LP, and define $x:V(H)\to[0,1]$ by $x(v)=\hat{x}_v$. Then $\hat{d}_{v,v'}\leq\mathsf{dist}^{*}_{H,x}(v,v')$ for all $v,v'\in V(H)$ and $\hat{d}_{e,e'}\leq\mathsf{dist}^{*}_{H,x}(e,e')$ for all $e,e'\in E(H)$. Consequently, $x$ is a fractional $(\gamma,\varphi)$-balanced separator in $H$ with $\operatorname{supp}(x)\subseteq R$.
\end{observation}

\begin{proof}
Let $\{\hat{x}_v,\hat{y}_e,\hat{d}_{v,v'},\hat{d}_{e,e'}\}$ be a feasible LP solution, and set $x(v)=\hat{x}_v$.
Fix $v$. We prove $\hat{d}_{v,v'}\leq\operatorname{dis}^{*}_{H,x}(v,v')$ by induction on the number of edges in a shortest path from $v$ to $v'$. The base case follows from $\hat{d}_{v,v}=x(v)=\operatorname{dis}^{*}_{H,x}(v,v)$. For the induction step, consider any shortest path from $v$ to $v'$:
\begin{align*}
\hat{d}_{v,v'}
&\leq \min_{v''\sim v'}\{\hat{d}_{v,v''}+x(v')\}\\
&\leq \min_{v''\sim v'}\{\operatorname{dis}^{*}_{H,x}(v,v'')+x(v')\}\\
&=\operatorname{dis}^{*}_{H,x}(v,v').
\end{align*}

Next, the hyperedge-distance constraints give
\[
\hat{d}_{e,e'}
\leq \min_{\substack{v\in e\\v'\in e'}}\hat{d}_{v,v'}
\leq \min_{\substack{v\in e\\v'\in e'}}\operatorname{dis}^{*}_{H,x}(v,v')
=\operatorname{dis}^{*}_{H,x}(e,e').
\]

Finally, all coefficients $\bar c_{e'}\gamma(e')$ are nonnegative. Hence, for every $e\in E(H)$, the LP balance constraint implies
\begin{align*}
\sum_{e'\in E(H)}
\mathsf{dist}^{*}_{H,x}(e,e')\bar c_{e'}\gamma(e')
&\geq
\sum_{e'\in E(H)}
\hat{d}_{e,e'}\bar c_{e'}\gamma(e')\\
&\geq
(1-\varphi)\sum_{e'\in E(H)}\bar c_{e'}\gamma(e').
\end{align*}
Therefore, $x$ is a fractional $(\gamma,\varphi)$-balanced separator. The support constraints also ensure $\operatorname{supp}(x)\subseteq R$.
\end{proof}

Every feasible solution of the LP induces a fractional $(\gamma,\varphi)$-balanced separator $x$ with $\operatorname{supp}(x)\subseteq R$. Conversely, every such separator, together with a fractional edge cover of $x$, extends to a feasible LP solution by setting the distance variables to the corresponding capped distances. 

Now we are ready to prove Lemma~\ref{lem:optimal-fractional-balanced-separator}. Compute an optimal LP solution $\{\hat{x}_v,\hat{y}_e,\hat{d}_{v,v'},\hat{d}_{e,e'}\}$ and return $x:V(H)\to[0,1]$ defined by $x(v)=\hat{x}_v$. By Observation~\ref{obs:lp-distance-bounds}, $x$ is a fractional $(\gamma,\varphi)$-balanced separator with $\operatorname{supp}(x)\subseteq R$.

To prove optimality, consider any other fractional $(\gamma,\varphi)$-balanced separator $x'$ supported on $R$, and let $y'$ be a minimum-cost fractional edge cover of $x'$. As shown above, $x'$ and $y'$ extend to a feasible LP solution with objective value $\sum_{e\in E(H)}\bar c_e y'(e)=\rho^*_{H,\mathbf c}(x')$. Since $\hat{y}$ fractionally covers $x$, optimality of the computed LP solution gives
\[
\rho^*_{H,\mathbf c}(x)
= \sum_{e\in E(H)}\bar c_e\hat{y}_e
\leq \sum_{e\in E(H)}\bar c_e y'(e)
=\rho^*_{H,\mathbf c}(x').
\]
Thus, $x$ minimizes $\rho^*_{H,\mathbf c}(x)$ among all fractional $(\gamma,\varphi)$-balanced separators supported on $R$.

The LP has polynomially many variables and constraints and can be constructed and solved in polynomial time.

\subsubsection{Rounding algorithm}

After computing $x$, we round it to an integral balanced separator under normalized edge costs. At a high level, the algorithm repeatedly cuts off pieces whose weighted mass satisfies the balance condition, stopping when the remaining region also satisfies this condition. This rounding procedure is the main ingredient in the proof of Theorem~\ref{thm:weighted-balanced-separator}. We formalize its guarantee in the following theorem.

\begin{theorem}
\label{thm:weighted-balanced-rounding}
Let $H$ be a hypergraph with normalized positive edge costs $\bar c_e$, a function $\gamma:E(H)\to[0,1]$, and a fractional $(\gamma,\varphi)$-balanced separator $x:V(H)\to[0,1]$ with $\operatorname{supp}(x)=R$, $\varphi\in(0,1)$ be a constant. One can compute in time $H^{\mathcal{O}(1)}$ a $(\gamma,\varphi')$-balanced separator $S\subseteq R$, where $\varphi'=2\varphi/(1+\varphi)$, satisfying
\[
\rho^*_{H,\mathbf c}(S)
\leq
\mathcal{O}(\log^2 n)\,
\rho^*_{H,\mathbf c}(x).
\]
\end{theorem}

We first introduce the notation used in the analysis. For $Q\subseteq V(H)$, define $x\sqcap Q:V(H)\to[0,1]$ by $(x\sqcap Q)(v)=x(v)$ when $v\in Q$ and $(x\sqcap Q)(v)=0$ otherwise. Write $\gamma(Q):=\sum_{e\in E(H):e\cap Q\neq\emptyset}\bar c_e\gamma(e)$ for the weighted mass of the hyperedges intersecting $Q$. If $\gamma(V(H))=0$, then $S=\emptyset$ satisfies Theorem~\ref{thm:weighted-balanced-rounding}, henceforth assume that $\gamma(V(H))>0$. For a vertex $u\in Q$ and a radius $r\in[0,1)$, define the ball $\mathcal{B}_u^Q(r):=\{v\in Q:\mathsf{dist}^{*}_{H[Q],x}(u,v)\leq r\}$. When $Q=V(H)$, we abbreviate $\mathcal{B}_u^{V(H)}(r)$ as $\mathcal{B}_u(r)$. 

We use the following two observations from Korchemna et al.~\cite{KorchemnaLSSX24}. The first follows from their Observation~5.7 by using $\bar c_e\gamma(e)$ as the edge weight, consistently with our weighted definitions of fractional balance and $\gamma(Q)$. It shows that choosing a sufficiently small radius $r$ ensures that the ball has weighted mass at most a small fraction of $\gamma(V(H))$, satisfying the desired balance condition. 

\begin{observation}
\label{obs:weighted-ball-mass}
For every $Q\subseteq V(H)$, $u\in Q$, and $r\in[0,1)$, we have $\gamma(\mathcal{B}_u^Q(r))\leq\frac{\varphi}{1-r}\gamma(V(H))$.
\end{observation}

The second observation constructs a fractional separator by normalizing the weights $x(v)$ in the region between two nested balls. We use the following special case of Observation~5.8 of
Korchemna et al.

\begin{observation}
\label{obs:ball-shell-separator}
Let $Q\subseteq V(H)$, let $u\in Q$, and set
$q:=\max_{v\in Q}x(v)$. Suppose that $0\le r<r'<1$ and
$2q\le r'-r$. Define $\widetilde{x}:Q\to[0,1]$ by
\[
\widetilde{x}(v):=
\begin{cases}
\dfrac{x(v)}{r'-r-q},
  & \text{if } v\in B_u^Q(r')\setminus B_u^Q(r),\\[4pt]
0, & \text{otherwise}.
\end{cases}
\]
Then $\widetilde{x}$ is a fractional
$(B_u^Q(r),\,Q\setminus B_u^Q(r'))$-separator in $H[Q]$.
\end{observation}

The third observation shows the relation between $\rho^*_{H,\mathbf c}(x)$ and $r$.
\begin{observation}
\label{obs:fractional-balanced-cost-lower-bound}
 Let $x$ be a fractional $(\gamma,\varphi)$-balanced separator, and set $r:=(1-\varphi)/2$ and $\bar c_{\min}:=\min_{e\in E(H)}\bar c_e$. Then $\rho^*_{H,\mathbf c}(x)/r\geq\bar c_{\min}$.
\end{observation}

\begin{proof}
By the definition of fractional balance, for every $e\in E(H)$,
\[
\sum_{e'\in E(H)}
\mathsf{dist}^{*}_{H,x}(e,e')\bar c_{e'}\gamma(e')
\geq
(1-\varphi)\gamma(V(H)).
\]
Since $\gamma(V(H))>0$, there exists $e'\in E(H)$ with $\mathsf{dist}^{*}_{H,x}(e,e')\geq1-\varphi$. As $H$ is connected, choose an induced path $P=(v_0,\ldots,v_\ell)$ with $v_0\in e$ and $v_\ell\in e'$. Its total $x$-weight is at least $1-\varphi$.

Let $V_0$ and $V_1$ consist of the even-indexed and odd-indexed vertices of $P$, respectively. Both sets are independent, so each hyperedge contains at most one vertex of each $V_i$. Thus, every fractional edge cover $y$ of $x$ satisfies $\sum_{e\in E(H)}y(e)\geq\sum_{v\in V_i}x(v)$ for $i\in\{0,1\}$. Consequently,
\begin{align*}
\rho^*_{H,\mathbf c}(x)
&\geq \bar c_{\min}
\max_{i\in\{0,1\}}\sum_{v\in V_i}x(v)\\
&\geq \frac{\bar c_{\min}}{2}
\sum_{j=0}^{\ell}x(v_j)\\
&\geq \frac{1-\varphi}{2}\bar c_{\min}
= r\bar c_{\min}.
\end{align*}
\end{proof}

The next observation gives a lower bound on $\rho^*_{H,\mathbf c}(x\sqcap \mathcal{B}_u(r))$.

\begin{observation}
\label{obs:ball-cover-lower-bound}
Let $x$ be a fractional $(\gamma,\varphi)$-balanced separator, and let $u\in V(H)$. Set $q:=\max_{v\in V(H)}x(v)$ and $\bar c_{\min}:=\min_{e\in E(H)}\bar c_e$. Suppose that $r:=(1-\varphi)/2$ and $q<r$. Then
\[
\rho^*_{H,\mathbf c}(x\sqcap\mathcal{B}_u(r))
\geq \frac{r-q}{2}\bar c_{\min}.
\]
\end{observation}

\begin{proof}
Choose an induced path from $u$ to a vertex outside $\mathcal{B}_u(r)$, and truncate it at its first vertex outside the ball. Write the resulting path as $P=(v_0,\ldots,v_\ell)$, where $v_0=u$. Thus, $v_0,\ldots,v_{\ell-1}\in\mathcal{B}_u(r)$ and $v_\ell\notin\mathcal{B}_u(r)$. Consequently,
\[
\sum_{i=0}^{\ell}x(v_i)
\geq \mathsf{dist}_{H,x}(u,v_\ell)>r.
\]
Since $x(v_\ell)\leq q$, we obtain $\sum_{i=0}^{\ell-1}x(v_i)>r-q$.

Let $V_0$ and $V_1$ consist of the even-indexed and odd-indexed vertices of $(v_0,\ldots,v_{\ell-1})$, respectively. Each hyperedge contains at most one vertex of each $V_j$, since $P$ is induced. Therefore,
\begin{align*}
\rho^*_{H,\mathbf c}(x\sqcap\mathcal{B}_u(r))
&\geq \bar c_{\min}
\max_{j\in\{0,1\}}\sum_{v\in V_j}x(v)\\
&\geq \frac{\bar c_{\min}}{2}
\sum_{i=0}^{\ell-1}x(v_i)\\
&\geq \frac{r-q}{2}\bar c_{\min}.
\end{align*}.
\end{proof}

We are now ready to describe a single cut-off step:

\begin{lemma}
\label{lem:weighted-cut-off}
Let $\varphi\in(0,1)$ be a constant, and set $r:=(1-\varphi)/2$. Given a connected hypergraph $H$ with $\bar c_{\min}>0$, a function $\gamma:E(H)\to[0,1]$ with $\gamma(V(H))>0$, a fractional $(\gamma,\varphi)$-balanced separator $x:V(H)\to[0,1]$ with $\operatorname{supp}(x)=R$, and a nonempty set $Q\subseteq V(H)$ satisfying
\[
x(v)<
\frac{r}{
36+8\log_2\!\left(
\frac{\rho^*_{H,\mathbf c}(x)}{r\bar c_{\min}}
\right)}
\qquad\text{for every }v\in Q,
\]
one can compute in polynomial time two disjoint sets $P,S\subseteq Q$ satisfying:
\begin{enumerate}
\item $P\neq\emptyset$, $S\subseteq R$, and $S$ is a $(P,Q\setminus P)$-separator in $H[Q]$.
\item $\gamma(P)\leq\frac{\varphi}{1-r}\gamma(V(H))$.
\item 
$
\rho^*_{H,\mathbf c}(S)
\leq
\mathcal{O}(\log n)
\frac{
36+8\log_2\!\left(
\frac{\rho^*_{H,\mathbf c}(x)}{r\bar c_{\min}}
\right)
}{r}
\rho^*_{H,\mathbf c}(x\sqcap P).
$
\end{enumerate}
\end{lemma}

\begin{proof}
Pick $u\in Q$, and set $\delta:=r/(9+2\log_2(\rho^*_{H,\mathbf c}(x)/(r\bar c_{\min})))$ and $q:=\max_{v\in Q}x(v)$. As above, $\rho^*_{H,\mathbf c}(x)\geq r\bar c_{\min}$, so $q<\delta/4\leq r/36$. Define $r_i:=r/2+i\delta/2$ and $L_i:=\mathcal{B}_u^Q(r_{i+1})\setminus\mathcal{B}_u^Q(r_i)$.

For every $i\geq1$, no hyperedge meets both $\mathcal{B}_u^Q(r_{i-1})$ and $L_i$, since otherwise a vertex in $L_i$ would have distance at most $r_{i-1}+q<r_i$ from $u$.

If $\mathcal{B}_u^Q(r_0)=\mathcal{B}_u^Q(r_2)$, then $L_1=\emptyset$, so take $i^*=1$. Otherwise, suppose $\mathcal{B}_u^Q(r_0)\subsetneq\mathcal{B}_u^Q(r_2)$ and let $v\in\mathcal{B}_u^Q(r_2)\setminus\mathcal{B}_u^Q(r_0)$. By the induced-path argument of Observation~\ref{obs:ball-cover-lower-bound},
\[
\rho^*_{H,\mathbf c}(x\sqcap\mathcal{B}_u^Q(r_1))
\geq
\rho^*_{H,\mathbf c}(x\sqcap\mathcal{B}_u^Q(r_0))
>
\frac{r/2-q}{2}\bar c_{\min}
>
\frac{2r\bar c_{\min}}{9}.
\]

Suppose, for a contradiction, that
\[
\rho^*_{H,\mathbf c}(x\sqcap L_i)
\geq
\rho^*_{H,\mathbf c}(x\sqcap\mathcal{B}_u^Q(r_{i-1}))
\]
for every integer $i\geq1$ with $r_{i+1}<r$. Choose an integer $i'$ satisfying
\[
2\left(3+\log_2\!\left(
\frac{\rho^*_{H,\mathbf c}(x)}{r\bar c_{\min}}
\right)\right)
\leq i'
\leq
2\left(4+\log_2\!\left(
\frac{\rho^*_{H,\mathbf c}(x)}{r\bar c_{\min}}
\right)\right).
\]
Then
\[
r_{i'}
=
\frac r2+\frac{i'\delta}{2}
\leq
\frac r2+
\left(4+\log_2\!\left(
\frac{\rho^*_{H,\mathbf c}(x)}{r\bar c_{\min}}
\right)\right)\delta
<
r.
\]

For every $1\leq i\leq i'-1$, no hyperedge meets both $\mathcal{B}_u^Q(r_{i-1})$ and $L_i$, as observed above. Thus, covering their union costs at least the sum of their individual covering costs, giving
\begin{align*}
\rho^*_{H,\mathbf c}(x\sqcap\mathcal{B}_u^Q(r_{i+1}))
&\geq
\rho^*_{H,\mathbf c}(x\sqcap\mathcal{B}_u^Q(r_{i-1}))
+\rho^*_{H,\mathbf c}(x\sqcap L_i)\\
&\geq
2\rho^*_{H,\mathbf c}(x\sqcap\mathcal{B}_u^Q(r_{i-1})).
\end{align*}
Starting from the lower bounds at $r_0$ and $r_1$, this doubles the costs along both the even-indexed and odd-indexed sequences. Consequently,
\begin{align*}
\rho^*_{H,\mathbf c}(x\sqcap\mathcal{B}_u^Q(r_{i'}))
&>
2^{\lfloor i'/2\rfloor}\frac{2r\bar c_{\min}}{9}\\
&\geq
2^{5/2+\log_2(\rho^*_{H,\mathbf c}(x)/(r\bar c_{\min}))}
\frac{2r\bar c_{\min}}{9}\\
&=
\frac{8\sqrt{2}}{9}\rho^*_{H,\mathbf c}(x)
>
\rho^*_{H,\mathbf c}(x),
\end{align*}

Therefore, there exists an index $i^*\in\{1,\ldots,i'-1\}$ satisfying
\[
\rho^*_{H,\mathbf c}(x\sqcap L_{i^*})
\leq
\rho^*_{H,\mathbf c}(x\sqcap\mathcal{B}_u^Q(r_{i^*-1})).
\]

Next, we describe how to compute the sets $P,S\subseteq Q$. We first find the index $i^*$ described above, which takes polynomial time. Define $\tilde{x}:V(H)\to[0,1]$ by $\tilde{x}(v):=x(v)/(\delta/2-q)$ for $v\in L_{i^*}$ and $\tilde{x}(v):=0$ otherwise. Since $q<\delta/4$, we have $\tilde{x}(v)<1$ for every vertex. Moreover, $\operatorname{supp}(\tilde{x})\subseteq L_{i^*}\cap R$.

By Observation~\ref{obs:ball-shell-separator}, the restriction of $\tilde{x}$ to $Q$ is a fractional $(\mathcal{B}_u^Q(r_{i^*}),Q\setminus\mathcal{B}_u^Q(r_{i^*+1}))$-separator in $H[Q]$. Let $n^*:=|\operatorname{supp}(\tilde{x})|=|L_{i^*}\cap R|$ and $n:=|V(H)|$. It is clear that $n^*<n$. Applying the weighted $(A,B)$-separator algorithm of Theorem~\ref{t:2} in $H[Q]$ gives a gives a $(\mathcal{B}_u^Q(r_{i^*}),Q\setminus\mathcal{B}_u^Q(r_{i^*+1}))$-separator $S\subseteq L_{i^*}\cap R$ satisfying 
\begin{align*}
\rho^*_{H,\mathbf c}(S)
&\leq
\mathcal{O}(\log(2+n^*))\rho^*_{H,\mathbf c}(\tilde{x})\\
&\leq
\frac{\mathcal{O}(\log n)}{\delta/2-q}
\rho^*_{H,\mathbf c}(x\sqcap L_{i^*})\\
&\leq
\mathcal{O}(\log n)\frac{4}{\delta}
\rho^*_{H,\mathbf c}(x\sqcap\mathcal{B}_u^Q(r_{i^*-1})).
\end{align*}

Let $P$ be the set of vertices reachable from $\mathcal{B}_u^Q(r_{i^*})$ in $H[Q]-S$. Then
\[
\mathcal{B}_u^Q(r_{i^*})
\subseteq P
\subseteq
\mathcal{B}_u^Q(r_{i^*+1}),
\]
so $P\neq\emptyset$, $P\cap S=\emptyset$, and $S$ is a $(P,Q\setminus P)$-separator in $H[Q]$. By Observation~\ref{obs:weighted-ball-mass},
\[
\gamma(P)
\leq
\gamma(\mathcal{B}_u^Q(r_{i^*+1}))
\leq
\frac{\varphi}{1-r_{i^*+1}}\gamma(V(H))
\leq
\frac{\varphi}{1-r}\gamma(V(H)).
\]
Finally, since $\mathcal{B}_u^Q(r_{i^*-1})\subseteq P$,
\[
\rho^*_{H,\mathbf c}(S)
\leq
\mathcal{O}(\log n)
\frac{
36+8\log_2\!\left(
\frac{\rho^*_{H,\mathbf c}(x)}{r\bar c_{\min}}
\right)
}{r}
\rho^*_{H,\mathbf c}(x\sqcap P).
\]
All steps can be performed in polynomial time.
\end{proof}

Since $\bar c_{\min}$ may be arbitrarily close to zero, we impose a positive lower bound on the normalized edge costs, increasing the weighted fractional edge-cover cost of $x$ by at most a factor of two. Lemma~\ref{lem:cost-flooring} defines the cost threshold and proves the factor-of-two bound.

Combining Lemmas~\ref{lem:weighted-cut-off} and~\ref{lem:cost-flooring}, we obtain the following cut-off guarantee, whose approximation factor is independent of the original minimum normalized edge cost.

\begin{lemma}
\label{lem:floored-cut-off}
Let $\varphi\in(0,1)$ be a constant, and set $r:=(1-\varphi)/2$. Given a connected hypergraph $H$ with $n$ vertices, normalized edge costs $\mathbf c$, a function $\gamma:E(H)\to[0,1]$ with $\gamma(V(H))>0$, a fractional $(\gamma,\varphi)$-balanced separator $x:V(H)\to[0,1]$ with $\operatorname{supp}(x)=R$ , and a nonempty set $Q\subseteq V(H)$ satisfying
\[
x(v)<
\frac{r}{36+8\log_2(2n/r)}
\qquad\text{for every }v\in Q,
\]
define $\widehat{\mathbf c}$ by $\hat c_e:=\max\{\bar c_e,\rho^*_{H,\mathbf c}(x)/n\}$. One can compute in polynomial time two disjoint sets $P,S\subseteq Q$ satisfying:
\begin{enumerate}
\item $P\neq\emptyset$, $S\subseteq R$, and $S$ is a $(P,Q\setminus P)$-separator in $H[Q]$.
\item $\gamma(P)\leq\frac{\varphi}{1-r}\gamma(V(H))$.
\item
$
\rho^*_{H,\widehat{\mathbf c}}(S)
\leq
\mathcal{O}(\log^2 n)\,
\rho^*_{H,\widehat{\mathbf c}}(x\sqcap P).
$
\end{enumerate}

\end{lemma}

\begin{proof}
Apply Lemma~\ref{lem:cost-flooring} to obtain
$\widehat{\mathbf c}$.
Keeping $x$ fixed, we apply the proof of
Lemma~\ref{lem:weighted-cut-off}, with covering costs $\widehat{\mathbf c}$, keeping the masses $\bar c_e\gamma(e)$ unchanged.
\begin{align*}
\rho^*_{H,\widehat{\mathbf c}}(S)
&\leq
\mathcal{O}(\log n)
\frac{36+8\log_2(2n/r)}{r}\,
\rho^*_{H,\widehat{\mathbf c}}(x\sqcap P)\\
&\leq
\mathcal{O}(\log^2 n)\,
\rho^*_{H,\widehat{\mathbf c}}(x\sqcap P).
\end{align*}

\end{proof}

For completeness, we give a self-contained description of the rounding algorithm, following the framework of Korchemna et al.~\cite{KorchemnaLSSX24}. Set $r:=(1-\varphi)/2$, and $t:=(36+8\log_2(2n/r))/r$. Our goal is to compute a $(\gamma,\varphi')$-balanced separator, where $\varphi':=\varphi/(1-r)=2\varphi/(1+\varphi)$. The modified cost vector $\widehat{\mathbf c}$ is computed once as described above and remains fixed throughout the algorithm.

We denote the cut-off routine established in Lemma~\ref{lem:floored-cut-off} by \textsc{CutOff}$(Q)$. It takes a nonempty set $Q\subseteq V(H)$ satisfying $x(v)<1/t$ for every $v\in Q$ and returns disjoint sets $P_i,S_i\subseteq Q$ satisfying the properties of that lemma.

The rounding algorithm is presented in Algorithm~\ref{alg:weighted-balanced-separator}. Initially, we set $S:=\{v\in V(H):x(v)\geq1/t\}$, and $Q:=V(H)\setminus S$. In each iteration, we call \textsc{CutOff}$(Q)$, add $S_i$ to $S$, and remove $P_i\cup S_i$ from $Q$. The loop terminates when $\gamma(Q)<\frac{\varphi}{1-r}\gamma(V(H))$, after which the algorithm returns $S$.

\begin{algorithm}
\caption{\textsc{BalancedSeparator}$(H,\widehat{\mathbf c},x,\gamma)$}
\label{alg:weighted-balanced-separator}
\begin{algorithmic}[1]
\State $n\gets|V(H)|$ and $r\gets(1-\varphi)/2$
\State $t\gets(36+8\log_2(2n/r))/r$
\State $S\gets\{v\in V(H):x(v)\geq1/t\}$
\State $Q\gets V(H)\setminus S$
\State $i\gets0$
\While{$\gamma(Q)\geq\frac{\varphi}{1-r}\gamma(V(H))$}
    \State $i\gets i+1$
    \State $(P_i,S_i)\gets\Call{CutOff}{Q}$
    \State $S\gets S\cup S_i$
    \State $Q\gets Q\setminus(P_i\cup S_i)$
\EndWhile
\State \Return $S$
\end{algorithmic}
\end{algorithm}

Let $k$ denote the number of calls to \textsc{CutOff}, and let
$Q_i$ be the vertices remaining after the $i$-th call.
Since every call removes a nonempty set $P_i$, we have $k\leq n$.
Together with the polynomial running time of \textsc{CutOff},
this gives polynomial running time for the algorithm.

Next need to prove that $S$ is a
$(\gamma,\varphi')$-balanced separator. The following two observations imply this fact.

\begin{observation}
\label{obs:pieces-separated}
At termination of Algorithm~\ref{alg:weighted-balanced-separator},
The set $S$ simultaneously separates $P_1,\ldots,P_k$ and
the final set $Q$ from one another. Consequently, every connected component
of $H-S$ is contained in some $P_i$ or in $Q$.
\end{observation}

\begin{proof}
Initially, $V(H)\setminus S=Q$. Inductively, suppose that $S$
separates the previously removed pieces from one another and
from the current $Q$. The call to \textsc{CutOff} returns $S_i$
separating $P_i$ from the remaining vertices of $Q$ in $H[Q]$.
Adding $S_i$ to $S$ preserves the previous separations and
separates $P_i$ from the remaining $Q$, establishing the invariant
for the next iteration.
\end{proof}

\begin{observation}
\label{obs:weighted-piece-balance}
At termination of Algorithm~\ref{alg:weighted-balanced-separator},
$\gamma(P_i)\leq\varphi'\gamma(V(H))$ for every $i\in[k]$, and
$\gamma(Q)\leq\varphi'\gamma(V(H))$.
\end{observation}

\begin{proof}
The bound on each $P_i$ follows from
Lemma~\ref{lem:floored-cut-off}.
The bound on the final $Q$ follows from the termination
condition of the while-loop.
\end{proof}

We next bound the instance-weighted fractional edge-cover value of the returned separator $S$.

\begin{observation}
\label{obs:weighted-separator-cost}
For fixed $\varphi\in(0,1)$, the separator returned by
Algorithm~\ref{alg:weighted-balanced-separator} satisfies
\[
\rho^*_{H,{\mathbf c}}(S)
\leq
\mathcal{O}(\log^2 n)\,
\rho^*_{H,{\mathbf c}}(x).
\]
\end{observation}

\begin{proof}
Let $S_0:=\{v\in V(H):x(v)\geq1/t\}$, so that
$S=S_0\cup\bigcup_{i=1}^k S_i$.
Note that
$\rho^*_{H,\widehat{\mathbf c}}(S_0)
\leq t\,\rho^*_{H,\widehat{\mathbf c}}(x\sqcap S_0)
\leq t\,\rho^*_{H,\widehat{\mathbf c}}(x)$.
Since no hyperedge meets two distinct pieces $P_i$,
restricting an optimal cover of $x$ to the edges meeting
each piece yields
$\sum_{i=1}^k\rho^*_{H,\widehat{\mathbf c}}(x\sqcap P_i)
\leq\rho^*_{H,\widehat{\mathbf c}}(x)$.
Thus, by Lemma~\ref{lem:floored-cut-off} and lemma~\ref{lem:cost-flooring}
\begin{align*}
\rho^*_{H,{\mathbf c}}(S)
\leq
\rho^*_{H,\widehat{\mathbf c}}(S)
&\leq
t\rho^*_{H,\widehat{\mathbf c}}(x)
+\mathcal{O}(\log^2 n)
\sum_{i=1}^k
\rho^*_{H,\widehat{\mathbf c}}(x\sqcap P_i)\\
&\leq
\mathcal{O}(\log^2 n)\,
\rho^*_{H,\widehat{\mathbf c}}(x)
\leq
\mathcal{O}(\log^2 n)\,
\rho^*_{H,{\mathbf c}}(x)
\end{align*}
where $t=\mathcal{O}(\log n)$ because $\varphi$ is fixed.
\end{proof}

To establish Theorem~\ref{thm:weighted-balanced-rounding}, we first construct the  cost
vector $\widehat{\mathbf c}$ for the given $x$, and then apply
Algorithm~\ref{alg:weighted-balanced-separator}.
Both steps take polynomial time.
Observations~\ref{obs:pieces-separated}
and~\ref{obs:weighted-piece-balance} establish the
$(\gamma,\varphi')$-balance of the returned set $S\subseteq R$.
Combining the separator-cost bound with the flooring inequality
gives $\rho^*_{H,\mathbf c}(S)
\leq\mathcal{O}(\log^2 n)\rho^*_{H,\mathbf c}(x)$,
completing the argument.

\subsubsection{Proof of theorem \ref{thm:weighted-balanced-separator}}

We obtain Theorem~\ref{thm:weighted-balanced-separator}
by combining the LP formulation with the rounding algorithm. If $Z=\emptyset$, then $S=\emptyset$ satisfies the claim.
Hence assume that $Z\neq\emptyset$. Compute a fractional $(\gamma,1/2)$-balanced separator $x$
supported in $R$ that minimizes $\rho^*_{H,\mathbf c}(x)$,
and apply Theorem~\ref{thm:weighted-balanced-rounding} to obtain a $(\gamma,2/3)$-balanced
separator $S\subseteq\operatorname{supp}(x)\subseteq R$.
Since $\gamma$ is a minimum-cost fractional edge cover of $Z$,
the correspondence between the two balance definitions implies
that $S$ is also a $(Z,2/3)$-balanced separator.

For every $(\gamma,1/2)$-balanced separator $S'\subseteq R$,
the indicator function $\mathbf{1}_{S'}$ is feasible for the LP.
Thus, optimality of $x$ and the rounding guarantee give
\[
\rho^*_{H,\mathbf c}(S)
\leq
\mathcal{O}(\log^2 n)\rho^*_{H,\mathbf c}(x)
\leq
\mathcal{O}(\log^2 n)\rho^*_{H,\mathbf c}(S').
\]
Both the LP and the rounding algorithm run in polynomial time,
which establishes the claimed running time and completes
the argument. 

\subsection{Algorithm for Instance Fractional Hypertree Width }

In this section, we prove Theorem~\ref{thm:ifhtw-approximation}.We first
show that, for every function $\gamma:E(H)\to[0,1]$, there
exists a $(\gamma,\frac12)$-balanced separator $S\subseteq V(H)$
satisfying $\rho^*_{H,\mathbf c}(S)\leq
\operatorname{ifhtw}(H,\mathbf c)$.

\begin{lemma}
\label{lem:weighted-balanced-separator-existence}
Let $H$ be a hypergraph with normalized nonnegative edge costs
$\bar c_e$. For every function $\gamma:E(H)\to[0,1]$,
there exists a $(\gamma,\frac12)$-balanced separator
$S\subseteq V(H)$ in $H$ satisfying
$\rho^*_{H,\mathbf c}(S)\leq\operatorname{ifhtw}(H,\mathbf c)$.
\end{lemma}

\begin{proof}
Let $D=(T,\beta)$ attain $w':=\operatorname{ifhtw}(H,\mathbf c)$,
and root $T$ arbitrarily. Assign each hyperedge $e$ to exactly
one bag containing it, with weight $\bar c_e\gamma(e)$.
The total assigned weight is $\gamma(V(H))$.

Traverse $T$ from bottom to top and choose the first
node $a$ whose subtree has total assigned weight at least
$\gamma(V(H))/2$. Every child subtree has weight less than
$\gamma(V(H))/2$, while the part outside the subtree rooted
at $a$ has weight at most $\gamma(V(H))/2$.

Set $S:=\beta(a)$. By the tree-decomposition properties, for
each connected component $C$ of $H-S$, all hyperedges
intersecting $C$ are assigned to nodes in a single component
of $T-a$. Hence $\gamma(C)\leq\gamma(V(H))/2$, so $S$ is
$(\gamma,\frac12)$-balanced. Finally, since $S$ is a bag of $D$,
we have $\rho^*_{H,\mathbf c}(S)\leq w'$.
\end{proof}

Next, following Robertson and Seymour, we present a single general
framework for constructing tree decompositions that applies
to different width measure.

\subsubsection{A general tree-decomposition framework}
\label{sec:general-tree-decomposition}

Following Robertson and Seymour, we describe a general framework
for constructing tree decompositions
(see also Cygan et al.~\cite{CFK+15}).
Let $G$ be a connected graph and let
$f:2^{V(G)}\to\mathbb{R}_{\geq0}$ be a monotone, subadditive
function satisfying $f(\emptyset)=0$, and $f(U)$ can be evaluated in polynomial time for every $U\subseteq V(G)$.
Define $\delta:=\max_{v\in V(G)}f(\{v\})$. The $f$-width of a tree decomposition $(T,\beta)$ is
$\max_{a\in V(T)}f(\beta(a))$.

Suppose that, for any $Z\subseteq W\subseteq V(G)$, we have
an algorithm that runs in polynomial time and computes a separator
$S\subseteq W$ satisfying $f(S)\leq w'$ and
$f(Z\cap V(C))\leq\varphi f(Z)$ for every connected component
$C$ of $G[W]-S$, where $\varphi\in(0,1)$.
Choose $\lambda$ such that
$\varphi\lambda+w'<\lambda-\delta$.
We show how to construct a tree decomposition of $G$
with $f$-width at most $\lambda+w'$.

Our algorithm uses a recursive procedure
$\textsc{Decompose}(W,Z)$, which returns a rooted tree
decomposition of $G[W]$ whose root bag contains the supplied
boundary $Z$.
At the beginning of each call, the following invariants hold:
\begin{enumerate}
\item $Z\subseteq W$, $f(Z)\leq\lambda$, and
      $W\setminus Z\neq\emptyset$.
\item Both $G[W]$ and $G[W\setminus Z]$ are connected.
\item $N_G(W\setminus Z)=Z$.
\end{enumerate}
The initial call is
$\textsc{Decompose}(V(G),\emptyset)$.

The first step is to construct a root bag $\widehat S$
satisfying:
\begin{enumerate}
\item[(a)] $Z\subsetneq\widehat S\subseteq W$.
\item[(b)] $f(\widehat S)\leq\lambda+w'$.
\item[(c)] For every connected component $C$ of
$G[W]-\widehat S$, we have $f(N_G(V(C)))\leq\lambda$.
\end{enumerate}
In property (a), $Z$ denotes the boundary supplied at the
beginning of the call. Below, we reuse $Z$ for the working
set, which may be enlarged.

While $Z\neq W$ and $f(Z)\leq\lambda-\delta$, add an arbitrary
vertex $u\in W\setminus Z$ to $Z$.
By subadditivity,
$f(Z\cup\{u\})\leq f(Z)+f(\{u\})\leq f(Z)+\delta$,
so we maintain $f(Z)\leq\lambda$.
If $Z=W$, return the one-bag decomposition with bag
$\widehat S=W$.
Since the supplied boundary was a proper subset of $W$,
property (a) holds. Properties (b) and (c) also follow
immediately.

Otherwise, $\lambda-\delta<f(Z)\leq\lambda$.
Apply the separator algorithm to $G[W]$ with the current
target set $Z$, obtaining $S\subseteq W$ with $f(S)\leq w'$.
Set $\widehat S:=Z\cup S$.
By subadditivity,
$f(\widehat S)\leq f(Z)+f(S)\leq\lambda+w'$,
which proves property (b).

To verify property (c), let $C$ be a connected component
of $G[W]-\widehat S$, and let $C'$ be the component of
$G[W]-S$ containing $C$.
Since $\widehat S$ contains the original boundary,
the neighborhood invariant at the beginning of the call
implies $N_G(V(C))\subseteq\widehat S$.
Every neighbor of $C$ outside $S$ belongs to $C'$, so
$N_G(V(C))\subseteq S\cup(Z\cap V(C'))$.
Consequently,
\begin{align*}
f(N_G(V(C)))
&\leq f(S)+f(Z\cap V(C'))\\
&\leq w'+\varphi f(Z)\\
&\leq w'+\varphi\lambda
<\lambda-\delta
\leq\lambda.
\end{align*}
Thus property (c) holds.

It remains to prove property (a).
If any vertex was added to $Z$ during the enlargement step,
then $\widehat S$ already contains a vertex outside the
boundary supplied at the beginning of the call.
Otherwise, $Z$ is unchanged, so $G[W\setminus Z]$ is connected
and $N_G(W\setminus Z)=Z$.
Suppose, for a contradiction, that $\widehat S=Z$.
Then $S\subseteq Z$.
Every vertex of $Z\setminus S$ has a neighbor in the connected
set $W\setminus Z$, so $G[W]-S$ is connected.
The balance guarantee therefore gives
$f(Z\setminus S)\leq\varphi f(Z)$.
Hence,
\begin{align*}
f(Z)
&\leq f(S)+f(Z\setminus S)\\
&\leq w'+\varphi f(Z)\\
&\leq w'+\varphi\lambda
<\lambda-\delta,
\end{align*}
contradicting $f(Z)>\lambda-\delta$.
This proves property (a).

With $\widehat S$ constructed, let $C_1,\ldots,C_k$ be the
connected components of $G[W]-\widehat S$, where possibly $k=0$.
For each $i\in[k]$, recursively invoke \textsc{Decompose} on
$(N_G[V(C_i)],N_G(V(C_i)))$, where $N_G[U]:=U\cup N_G(U)$.
These calls satisfy the invariants: property~(c) bounds the
cost of each boundary, while the connectedness and neighborhood
conditions follow from the definition of $C_i$.
Let $(T_i,\beta_i)$ be the decomposition returned by the
$i$-th call, whose root bag contains $N_G(V(C_i))$.

We construct $(T_W,\beta_W)$ by creating a root $r$ with
$\beta_W(r):=\widehat S$ and attaching each $(T_i,\beta_i)$
below $r$ as a subtree.
By construction, $(T_W,\beta_W)$ is a tree decomposition
of $G[W]$ with root bag $\widehat S$.
Property~(b), together with the width bounds of the recursive
decompositions, implies that its $f$-width is at most
$\lambda+w'$.

It remains to bound the number of recursive calls.
By property~(a), each call places at least one vertex from
its incoming core into its root bag, and these vertices
are distinct across calls.
Hence there are at most $n$ calls, and each requiring
$\lVert G\rVert^{O(1)}$ time, the total running time is
$n\cdot\lVert G\rVert^{O(1)}=\lVert G\rVert^{O(1)}$.

\subsubsection{Proof of Theorem~\ref{thm:ifhtw-approximation}}

Set $f(U):=\rho^*_{H,\mathbf c}(U)$ for every
$U\subseteq V(H)$.
This function is monotone and subadditive, satisfies
$f(\emptyset)=0$, and can be evaluated by linear programming.
Compute $\delta:=\max_{v\in V(H)}f(\{v\})$.
If $\delta>\omega'$, we correctly conclude that
$\operatorname{ifhtw}(H,\mathbf c)>\omega'$,
since every vertex belongs to some bag of every decomposition.
Otherwise, $\delta\leq\omega'$.

By Lemma~\ref{lem:weighted-balanced-separator-existence}
and Theorem~\ref{thm:weighted-balanced-separator},
each recursive call computes a $(Z,\frac23)$-balanced separator
of cost at most $b:=C_0\omega'\lceil\log_2 n\rceil^2$ whenever
$\operatorname{ifhtw}(H,\mathbf c)\leq\omega'$,
where $C_0$ is a universal constant.
If the separator cost exceeds $b$, we conclude that
$\operatorname{ifhtw}(H,\mathbf c)>\omega'$.

Apply the general framework with $\varphi:=2/3$ and $\lambda:=3b+6\delta$.
Since the costs are positive, $\delta>0$, and
$\varphi\lambda+b=\lambda-2\delta<\lambda-\delta$.
Therefore, if the algorithm does not conclude that
$\operatorname{ifhtw}(H,\mathbf c)>\omega'$,
the framework returns a tree decomposition $D=(T,\beta)$
satisfying
\begin{align*}
\max_{a\in V(T)}\rho^*_{H,\mathbf c}(\beta(a))
&\leq\lambda+b\\
&=4b+6\delta\\
&=\mathcal{O}(\omega'\log^2 n).
\end{align*}

The framework makes at most $n$ recursive calls, each taking
polynomial time. Hence the entire algorithm runs in polynomial
time.
All constants are independent of $c_{\max}/c_{\min}$,
which proves the theorem.

\end{document}